\pdfoutput=1
\documentclass[acmsmall,screen,nonacm]{acmart}
\setcopyright{none}
\renewcommand\footnotetextcopyrightpermission[1]{}
\acmJournal{TOSEM}
\usepackage{longtable,booktabs,array,calc,framed}
\AtBeginDocument{\let\lpfidus\_\renewcommand{\_}{\lpfidus\allowbreak}}
\providecommand{\tightlist}{\setlength{\itemsep}{0pt}\setlength{\parskip}{0pt}}
\makeatletter
\newsavebox\pandoc@box
\newcommand*\pandocbounded[1]{%
  \sbox\pandoc@box{#1}%
  \Gscale@div\@tempa{\textheight}{\dimexpr\ht\pandoc@box+\dp\pandoc@box\relax}%
  \Gscale@div\@tempb{\linewidth}{\wd\pandoc@box}%
  \ifdim\@tempb\p@<\@tempa\p@\let\@tempa\@tempb\fi
  \ifdim\@tempa\p@<\p@\scalebox{\@tempa}{\usebox\pandoc@box}%
  \else\usebox{\pandoc@box}%
  \fi}
\makeatother
\newlength{\cslhangindent}
\newlength{\csllabelwidth}
\newenvironment{CSLReferences}[2]
 {\begin{list}{}{\setlength{\itemindent}{0pt}\setlength{\leftmargin}{0pt}\setlength{\parsep}{0pt}%
  \ifodd #1\setlength{\leftmargin}{\cslhangindent}\setlength{\itemindent}{-1\cslhangindent}\fi
  \setlength{\itemsep}{#2\baselineskip}}\small
  \renewcommand{\bibitem}[2][]{\item\relax}}
 {\end{list}}

\newcommand{\CSLLeftMargin}[1]{\parbox[t]{\csllabelwidth}{\strut#1\strut}}
\newcommand{\CSLRightInline}[1]{\parbox[t]{\linewidth - \csllabelwidth}{\strut#1\strut}}

\providecommand{\citeproctext}{}

\renewenvironment{quote}{\begin{framed}\small}{\end{framed}}
\AtBeginEnvironment{longtable}{\small}
\makeatletter\def\verbatim@font{\footnotesize\ttfamily}\makeatother
\DeclareUnicodeCharacter{2009}{\,}\DeclareUnicodeCharacter{202F}{\,}\DeclareUnicodeCharacter{2002}{\enspace}
\DeclareUnicodeCharacter{2011}{-}\DeclareUnicodeCharacter{2013}{--}\DeclareUnicodeCharacter{2192}{$\rightarrow$}

\begin{document}
\title{Loaded but Not Fixed: An Empirical Study of Livepatch Fidelity in Linux}
\titlenote{Preprint. Under review at ACM Transactions on Software Engineering and Methodology (TOSEM). The details of three findings under coordinated disclosure are withheld from this version.}
\author{S. Kazuru}
\orcid{0009-0002-4099-1059}
\email{kazuruuni@gmail.com}
\begin{abstract}
Linux distributions ship kernel security fixes as livepatches, which replace vulnerable functions without a reboot. A
loaded livepatch reports itself enabled, but nothing checks that the running code is its fix, and to our knowledge no
study has measured how often it is not. LPFid, our static checks of this property, livepatch fidelity, compare a
livepatch with an independent compile of its source fix. We applied them to 681 livepatches from six distributions, 680
Oracle Ksplice updates, modules from 230 real kernel fixes, and 5,383 injected faults. Almost all shipped livepatches
put their fix into effect, but four shipped security fixes do not. One is an openEuler hotpatch, since corrected by its
vendor, and the details of the other three are withheld here while coordinated disclosure with their vendors is open.
The openEuler
hotpatch and two of the others carry the fixed code in a compiler-made clone that they never register. All three come
from one kpatch-build rule, which omits the clone for every fix of this shape, 0.5\% of sampled stable fixes. Each loaded
and reported success, and one shipped for 19 months. LPFid flagged every fault we found, in seconds per livepatch, with
no false alarm on held-out kpatch-build modules. Distributions should run such a check before signing and report a
livepatch as fixed only once verified.
\end{abstract}
\maketitle
\section{Introduction}\label{introduction}

Security fixes to the Linux kernel arrive at a high rate. A recent study
counts 6,464 Common Vulnerabilities and Exposures entries (CVEs) issued
against the kernel since it became its own CVE Numbering Authority (CNA)
{[}76{]}. In 2026 the kernel's CNA was one of the six issuers behind two
thirds of a rise that more than doubled all CVE records {[}40{]}. A
kernel fix normally takes effect only after a reboot, which interrupts
every service the machine runs, so operators often delay it and the
vulnerability stays open while they wait {[}14, 102{]}. The wait
matters, because exploits tend to arrive while most systems are still
unpatched. In a study of 8.4 million hosts, the median share of
vulnerable hosts already patched when an exploit appeared was at most
14\% {[}64{]}. \emph{Live patching} removes that wait. It replaces the
vulnerable functions inside the running kernel, and the major
distributions now deliver security fixes this way {[}7, 77, 83{]}.

A livepatch is a kernel module that carries new versions of the
functions a fix changes. A tool called a \emph{generator} builds it from
the source fix. Two open generators work on compiled code, kpatch-build
{[}37{]} and, since Linux 6.19, the in-tree klp-build {[}50{]}. Once the
module is loaded, the kernel redirects calls from each old function to
its replacement. The operator then sees three signals that the patch is
in place. The module has loaded, its \texttt{enabled} flag reads 1, and
its \texttt{transition} flag has returned to 0 {[}47{]}.

These signals show that the kernel accepted the module, not that the
module delivers the fix. Research evaluations rest on the same kind of
evidence. KShot judged kernel patches correct when no panic, crash or
log error appeared {[}102{]}, newer systems take the patch itself on
trust {[}23, 94{]}, and patch presence tests look for the fix's code
without asking whether the kernel calls it {[}15, 96{]}. Measurements of
patch deployment count a host as patched once the fix is installed
{[}64{]}. To the best of our knowledge, no study has examined whether
the livepatches that distributions ship put into effect the fix they
were built from.

A shipped module shows why this matters. openEuler's hotpatch for
CVE-2025-21727, a use-after-free in the kernel's parallel processing
helper, carries the fixed code of \texttt{padata\_free\_shell()}. The
compiler had split that function in two, a small wrapper and a second
copy that holds the body, called a \emph{clone}, and the fix changes
only the clone. The module never tells the kernel to replace either
piece, so on a running kernel it loads, reports \texttt{enabled} and
completes its transition while the old body keeps running (Fig. 1). We
call a module that is loaded and enabled but does not put into effect
the fix it was built from a \emph{fidelity failure}.

\begin{figure}
\centering
\includegraphics[width=1\linewidth,height=\textheight,keepaspectratio,alt={The openEuler hotpatch for CVE-2025-21727 on a running kernel. GCC splits padata\_free\_shell into a wrapper and a .part clone that holds the body. The module carries the fixed clone, but its table of replaced functions names neither function, so the kernel keeps running the original clone, while padata\_replace, which the table does name, is redirected.}]{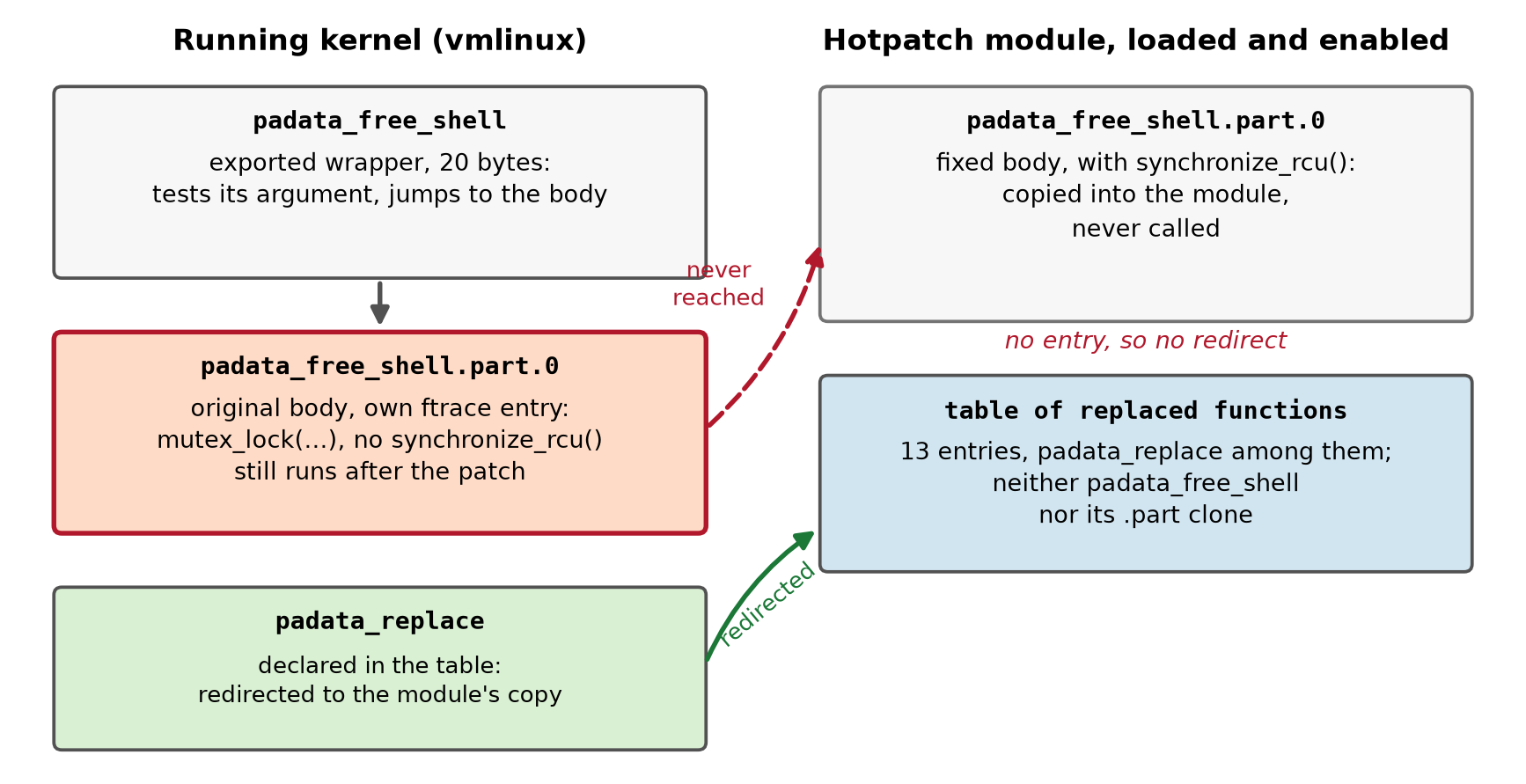}
\caption{The openEuler hotpatch for CVE-2025-21727 on a running kernel.
GCC splits \protect\texttt{padata\_free\_shell} into a wrapper and a
\protect\texttt{.part} clone that holds the body. The module carries the
fixed clone, but its table of replaced functions names neither function,
so the kernel keeps running the original clone, while
\protect\texttt{padata\_replace}, which the table does name, is
redirected.}
\Description{The openEuler hotpatch for CVE-2025-21727 on a running kernel. GCC splits padata\_free\_shell into a wrapper and a .part clone that holds the body. The module carries the fixed clone, but its table of replaced functions names neither function, so the kernel keeps running the original clone, while padata\_replace, which the table does name, is redirected.}
\end{figure}

Studying fidelity is not straightforward. First, there is no ground
truth. A livepatch is a binary module and the vendor publishes only the
source fix, so what the module should contain has to be rebuilt. Second,
two builds of the same source name the same code in different ways,
through compiler suffixes such as \texttt{.isra} and \texttt{.part} and
through local symbols, so a plain comparison of names raises false
alarms. Third, the kernel's own signals report success for faulty
modules, so loading a module does not reveal a fault.

In this paper, we conduct the first empirical study of livepatch
fidelity. To this end, we built LPFid (LivePatch Fidelity), a set of
static checks that compare a module with an independent compile of the
same patched source and with the kernel image it will patch. We applied
it to 681 livepatch modules shipped by Amazon Linux 2023, Red Hat
Enterprise Linux (RHEL) 9 and 10, openEuler, OpenAnolis, Ubuntu 22.04
and SUSE Linux Enterprise 15, and to 680 of Oracle's Ksplice updates for
the same RHEL 9 and Ubuntu kernels. We also applied it to modules we
built from 230 real kernel fixes with both open generators, and to 5,383
faults injected into those modules. The study answers four research
questions (Fig. 2):

\begin{itemize}
\tightlist
\item
  \textbf{RQ1} Do shipped livepatches put their fix into effect?
\item
  \textbf{RQ2} Where do fidelity failures come from?
\item
  \textbf{RQ3} Would today's signals and checks notice?
\item
  \textbf{RQ4} What does a check against an independent compile catch,
  and at what cost?
\end{itemize}

\begin{figure}
\centering
\includegraphics[width=1\linewidth,height=\textheight,keepaspectratio,alt={From a source fix to a patched kernel. A generator builds a livepatch module from the fix, and the kernel's loader and livepatch core apply it. LPFid compares the module with an independent compile of the same patched source and with the kernel image. Red tags mark where RQ1 to RQ3 look, and the blue tag the checks that RQ4 evaluates.}]{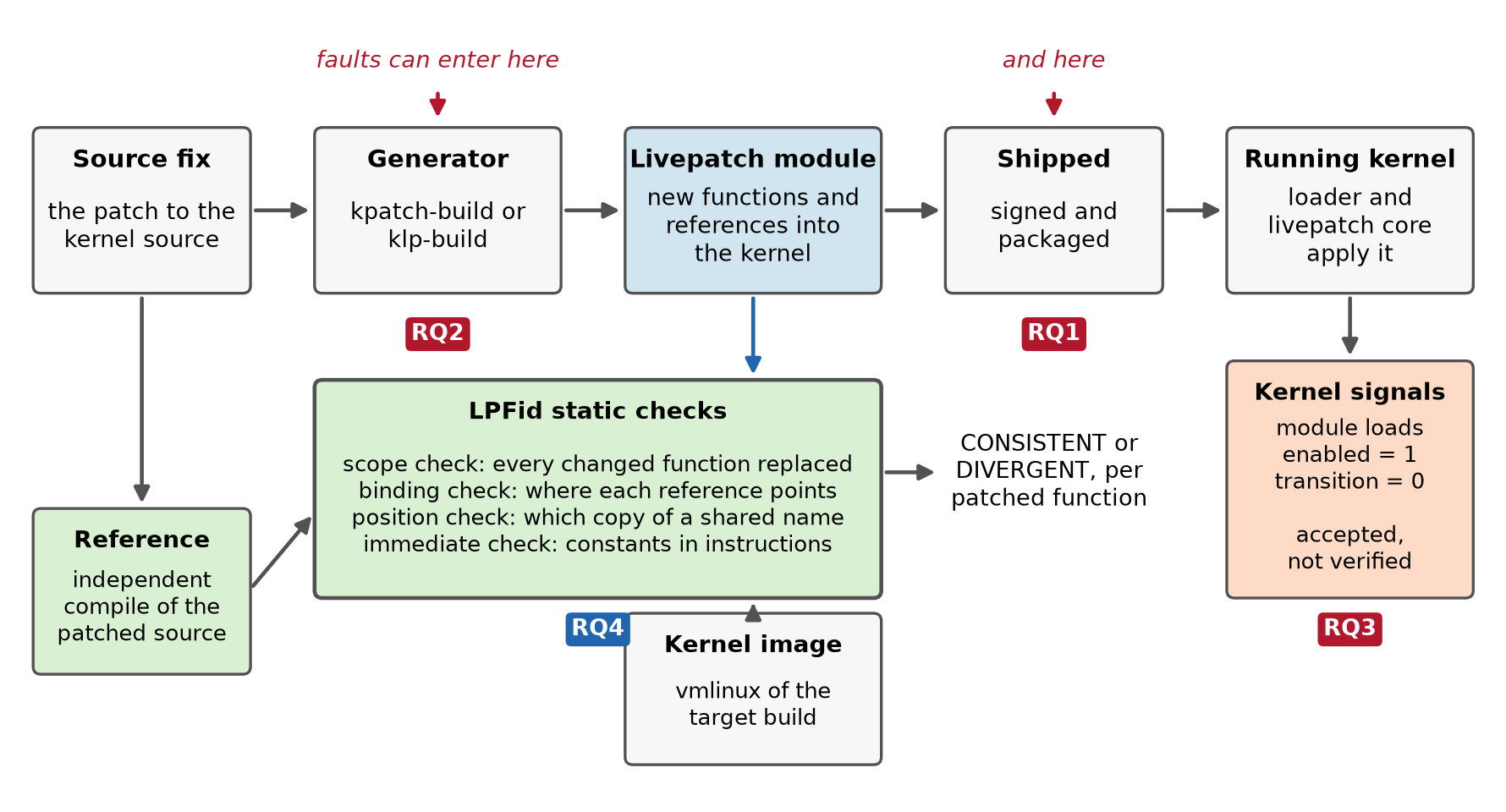}
\caption{From a source fix to a patched kernel. A generator builds a
livepatch module from the fix, and the kernel's loader and livepatch
core apply it. LPFid compares the module with an independent compile of
the same patched source and with the kernel image. Red tags mark where
RQ1 to RQ3 look, and the blue tag the checks that RQ4 evaluates.}
\Description{From a source fix to a patched kernel. A generator builds a livepatch module from the fix, and the kernel's loader and livepatch core apply it. LPFid compares the module with an independent compile of the same patched source and with the kernel image. Red tags mark where RQ1 to RQ3 look, and the blue tag the checks that RQ4 evaluates.}
\end{figure}

In summary, this paper makes the following contributions:

\begin{enumerate}
\def\labelenumi{\arabic{enumi}.}
\tightlist
\item
  \emph{A field study of shipped livepatches} (Section 5.1). Shipped
  modules almost always put their fix into effect, but three security
  livepatches do not, the openEuler hotpatch above and two livepatches
  whose details are withheld from this version. The openEuler hotpatch
  fails on two architectures in two different ways. The openEuler
  security team confirmed the omission and released a corrected
  hotpatch, 19 months after the first release with it. Every Ksplice and
  klp-ccp unit we triaged is complete, except one unit for a further
  withheld fix, which leaves one changed function out.
\item
  \emph{A root cause in one generator rule} (Section 5.2). When a fix
  changes only a clone that the kernel could redirect on its own, kpatch
  copies the fixed clone into the module but does not list it among the
  functions to replace. All three shipped faults come from this rule.
  About one in 190 of the small stable fixes we sampled has this shape,
  and kpatch-build left the clone out of every such module it built,
  while klp-build and Ksplice replace the clone. Both open generators
  also built other modules that load cleanly but are wrong.
\item
  \emph{Evidence that the kernel's signals do not tell} (Section 5.3).
  The kernel accepted every real fault and most injected ones.
\item
  \emph{LPFid, a check against an independent compile} (Section 5.4). It
  flags every real fault the study found, with no false alarm on
  held-out kpatch-build output, in seconds per module. The checks, the
  injected faults and the data are available as stated under Data
  availability.
\end{enumerate}

The rest of this paper is organised as follows. Section 2 gives the
background on live patching, and Section 3 defines fidelity and the
checks of LPFid. Section 4 describes the study design, and Section 5
answers the research questions. Section 6 discusses the implications,
Section 7 the threats to validity and Section 8 related work. Section 9
concludes.

\section{Background}\label{background}

\subsection{From source fix to patched
kernel}\label{from-source-fix-to-patched-kernel}

A livepatch starts as a source fix, usually an upstream commit taken
into a vendor kernel, and the module built from it belongs to one kernel
build. Because distribution kernels take fixes out of order {[}43{]},
the same fix is built again for every supported kernel, each time by a
separate run of the generator.

A generator turns the fix into a module (\texttt{.ko}) holding the new
versions of the changed functions and metadata naming each original
function (\texttt{struct\ klp\_func}), grouped by object
(\texttt{vmlinux}, the kernel image, or a module) {[}47{]}. When the
patch is enabled, the livepatch core finds each original function
through kallsyms, the kernel's run-time symbol table, applies the
module's livepatch relocations (Section 2.2), and installs a handler in
ftrace, the kernel's function tracer, that redirects calls to the
replacement. Tasks then switch to the new code one at a time, and
\texttt{/sys/kernel/livepatch/\textless{}patch\textgreater{}/transition}
reads 0 once all have switched. The consistency model decides
\emph{when} a task runs the replacement code, and nothing in it looks at
\emph{what} that code is.

\subsection{The livepatch module at the ELF
level}\label{the-livepatch-module-at-the-elf-level}

A livepatch module is an object file in the Executable and Linkable
Format (ELF). Compiled code refers to other functions and data by name,
and a \emph{relocation} is the entry that tells the loader to fill in
the address of that name once it is known. Replacement functions usually
refer to functions and data that the kernel does not export. The loader
resolves only exported symbols, so the livepatch form of ELF carries
these references in relocation sections named
\texttt{.klp.rela.\textless{}obj\textgreater{}.\textless{}section\textgreater{}},
which the loader skips {[}48{]}. Each symbol they reference is named
\texttt{.klp.sym.\textless{}obj\textgreater{}.\textless{}name\textgreater{},\textless{}sympos\textgreater{}}
and is resolved by the livepatch core at enable time {[}48{]}.

\emph{Symbol position.} \texttt{\textless{}sympos\textgreater{}}
separates symbols that share a name in one object, which is common for
\texttt{static} functions and compiler clones such as
\texttt{.constprop.0}. It counts the copies of a name in kallsyms order,
starting at 1, and is 0 for a unique name {[}48, 51{]}. The core rejects
a symbol only when the name is absent, when the position is 0 but the
name has several copies, or when no copy has the given position
{[}51{]}. So if a name has four copies, positions 1 to 4 all load, and
the kernel cannot tell which copy the fix meant.

\subsection{Generators}\label{generators}

\emph{kpatch-build} {[}37{]} builds the kernel with and without the fix
and recompiles each changed object with one section per function. Its
\texttt{create-diff-object} step compares each object pair, decides
which functions changed, and extracts them together with the symbols and
relocations they need. References to unexported and local symbols are
rewritten in livepatch form, with each position computed from the
kernel's symbol table.

How \texttt{create-diff-object} treats compiler clones such as
\texttt{.part.0} and \texttt{.cold}, and what this does when a fix
changes only a clone, is the subject of Section 5.2.

Since Linux 6.19 the kpatch project describes itself as in maintenance
mode and names klp-build as its replacement {[}37{]}. \emph{klp-build}
{[}50{]}, in the kernel tree from 6.19, follows the same plan with
objtool, finding the changed functions by per-function checksums,
copying them out and converting them to livepatch form. It too counts
same-named symbols to compute positions {[}53{]}. Red Hat backports
klp-build to its 6.12 kernel and builds the RHEL 10 livepatches for
x86-64 with it, while RHEL 9 still uses kpatch-build (Section 4.1).
SUSE's \emph{klp-ccp} {[}82{]}, also open, works at the source level
instead, extracting the changed functions and what they depend on into a
new source file that is compiled into the module, and SUSE builds its
livepatches with it. Oracle's \emph{Ksplice} does not produce a
livepatch module at all (Section 4.1).

\subsection{Checks in the toolchain
today}\label{checks-in-the-toolchain-today}

Five kinds of check run between a source fix and a patched kernel (Table
1). kpatch's own guide says that ``kpatch provides \emph{some}
guarantees, but it does not guarantee that all patches are safe to
apply'' and asks that every patch be analysed by a human {[}38{]}.

\begin{longtable}[]{@{}
  >{\raggedright\arraybackslash}p{(\linewidth - 6\tabcolsep) * \real{0.2500}}
  >{\raggedright\arraybackslash}p{(\linewidth - 6\tabcolsep) * \real{0.2500}}
  >{\raggedright\arraybackslash}p{(\linewidth - 6\tabcolsep) * \real{0.2500}}
  >{\raggedright\arraybackslash}p{(\linewidth - 6\tabcolsep) * \real{0.2500}}@{}}
\caption{Existing checks between a source fix and a patched kernel, when
each runs, what it examines, and what it cannot see.}\tabularnewline
\toprule\noalign{}
\begin{minipage}[b]{\linewidth}\raggedright
Check
\end{minipage} & \begin{minipage}[b]{\linewidth}\raggedright
When it runs
\end{minipage} & \begin{minipage}[b]{\linewidth}\raggedright
What it examines
\end{minipage} & \begin{minipage}[b]{\linewidth}\raggedright
What it cannot see
\end{minipage} \\
\midrule\noalign{}
\endfirsthead
\toprule\noalign{}
\begin{minipage}[b]{\linewidth}\raggedright
Check
\end{minipage} & \begin{minipage}[b]{\linewidth}\raggedright
When it runs
\end{minipage} & \begin{minipage}[b]{\linewidth}\raggedright
What it examines
\end{minipage} & \begin{minipage}[b]{\linewidth}\raggedright
What it cannot see
\end{minipage} \\
\midrule\noalign{}
\endhead
\bottomrule\noalign{}
\endlastfoot
Module loader {[}38, 49{]} & Module load & Signature (if enforced),
exported-symbol cyclic redundancy checks (CRCs) & Livepatch symbols and
relocations, which it skips by design \\
Livepatch core {[}51{]} & Enable, or later load of a target module &
Each original function and \texttt{.klp.sym} symbol exists; position 0
is unique; a non-zero position names an existing copy & Whether the
chosen copy is the one the fix meant; wrong addends; wrong callees with
valid names; function bodies \\
kpatch-build checks {[}37, 38{]} & Build & The change fits kpatch's
model: changed sections included, no data or \texttt{\_\_init} changes,
static locals correlated, exported application binary interface (ABI)
unchanged & Whether the emitted relocations, positions and code match
the patched build \\
Livepatch selftests {[}52{]} & Kernel testing & The core's behaviour on
its own test modules, via kernel log messages & Any vendor or generated
module \\
objtool in klp-build {[}53{]} & Build & Changed functions can be found
and copied, and their references converted & Whether the converted
references bind as in the patched build \\
\end{longtable}

None of these checks compares the delivered code with the source fix,
and Section 3 defines that comparison.

\section{Livepatch fidelity and
LPFid}\label{livepatch-fidelity-and-lpfid}

This section states what we trust, defines when a module delivers its
fix, classifies the ways it can fail, and describes the checks that test
the definition.

\subsection{Trust model}\label{trust-model}

A livepatch reaches a running kernel through a source fix, a generator,
the loader and the livepatch core. We trust the kernel at apply time and
distrust the step that produces the module, the reverse of KShot, which
trusts the patch source and not the kernel {[}101, 102{]}.

We take four things as given. The pinned source tree and the fix are the
specification, so a wrong fix delivered faithfully is faithful, and
judging the fix is the task of work such as KLAUS {[}89{]}. The full
compiler banner in each object's \texttt{.comment} section identifies
the toolchain, because two builds of one compiler version can inline
differently. The reference build, an ordinary compile of the patched
tree with the kernel's configuration, toolchain and full build command,
holds each function as the fix intends, because it bypasses the
generator. The full command matters because some settings that change
inlining are passed to make rather than kept in the configuration
(Appendix C), and inlining decides which functions appear in a binary
{[}29{]}. The symbol table of the pinned kernel image describes what the
loader binds to.

The generator decides which functions changed, how the symbols of the
two builds correspond, what to copy into the module and how each
reference into the kernel is written, and any of these can be wrong
without stopping the build. A later step such as signing or packaging
could also change the module's bytes. As Enoki does for the developers
of live-upgraded schedulers, we treat the generator as ``trusted but
clumsy'' {[}63{]}, so its faults are mistakes, not attacks. An adversary
who controls both the module and the reference defeats any differential
check, and bugs in the consistency model, which decides when each task
switches to the new code {[}47{]}, are also outside our model.

The faults that matter are the silent ones. The build succeeds, the
loader accepts the module, the patch reports \texttt{enabled} and the
transition completes, while the vulnerable path stays reachable and
monitoring reports it fixed. A loud fault, such as a build error or a
rejected module, is visible and gets acted on.

\subsection{Definition}\label{definition}

Fix a pinned kernel build \(K\), made of a source tree \(S\), a
configuration and a toolchain. Let \(\Delta\) be a source fix and
\(S' = S + \Delta\). The reference build \(R\) is an ordinary compile of
\(S'\) with the same configuration and toolchain. A livepatch module
\(M\) for \(\Delta\) on \(K\) contains replacement functions, a table
that tells the livepatch core which original functions they replace, and
relocations that bind their code to the running kernel.

Let \(F_\Delta\) be the set of functions whose compiled code in \(R\)
differs from that in the build of \(S\). This is a property of compiled
code, not of the diff, so it includes callers into which a changed
function was inlined and excludes functions whose source changed but
whose code did not. The first case is common, because at high
optimisation about 30\% of vulnerable source functions are inlined into
other functions {[}28{]}. Let \(F_M\) be the set of functions that \(M\)
declares as replacements.

Each relocation \(r\) in a function has a site, a type, a target and an
addend. At load time the target resolves to an entity, which is one
particular function, data object or location in the module. A target
written as
\texttt{.klp.sym.\textless{}object\textgreater{}.\textless{}name\textgreater{},\textless{}pos\textgreater{}}
{[}48{]} resolves to the copy of that name at that position, so two
copies of one name are different entities. The \emph{binding} of \(r\)
is its type, the entity it resolves to and the effective offset into
that entity, so \texttt{obj+0} and \texttt{obj+8} are different
bindings.

\(M\) is \emph{faithful} to \(\Delta\) on \(K\) when four conditions
hold.

\begin{enumerate}
\def\labelenumi{\arabic{enumi}.}
\tightlist
\item
  \emph{Scope:} \(F_\Delta \subseteq F_M\). Extra replacements are
  allowed if they are themselves faithful.
\item
  \emph{Binding:} for every \(f \in F_M\), the relocations of \(f\) in
  \(M\), in offset order, have the same bindings as those of \(f\) in
  \(R\).
\item
  \emph{Body:} for every \(f \in F_M\), the bytes of \(f\) outside
  relocation fields equal those in \(R\).
\item
  \emph{Eligibility and state:} the module declares every callback,
  shadow variable and replace behaviour the fix needs, and nothing that
  undoes it.
\end{enumerate}

The conditions are structural, so they can be checked on the module, the
reference and the kernel image without running anything. They imply that
the module behaves as the fix intends under three assumptions. The
reference must be the intended fix, each bound entity must be the one
the fix's source file names, and equal bytes must have equal effect. A
module that differs from \(R\) without changing behaviour therefore
counts as unfaithful, and the false alarms of Section 5.4 measure what
this choice costs.

Condition 1 is stricter than the effect of the fix, because it counts
compiled code. A function of \(F_\Delta\) that a module does not replace
leaves the fix in effect when it holds no changed line, when the running
kernel reaches it only through replaced code, when it is an
initialisation or exit function, when its change comes from outside the
claimed fix or is made unnecessary by the vendor's own form of the fix,
or when the fault the fix closes has no path in the vendor's kernel. We
call a module \emph{complete} when every function it leaves out is
closed in one of these ways, and Section 4.2 describes how each is
decided. A module that leaves out a changed function that the running
kernel still reaches is not complete. The counts of Section 5.1 are
counts of complete modules. A \emph{fidelity failure} is a module that
loads, reports itself enabled and completes its transition while it is
not complete or violates condition 2, 3 or 4.

\subsection{Fault classes}\label{fault-classes}

We derived the fault classes from the history of kpatch, the older of
the two open generators. Of the 867 commits that touch it, 206 look like
fixes. We coded each for whether the commit fixes a generator defect,
the symptom before the fix, and the fault class, from its message and
diff with a written codebook that the archive gives.

Of the 206 commits, 123 fix a generator defect. Most of these defects
were loud, as 65 stopped the build, 7 the load and 7 the enable. Fifteen
were silent, and for 29 the commit does not show the symptom. Table 2
lists the classes, and Section 4.4 the operators. A \emph{binding} fault
resolves a relocation to a different entity, as when kpatch computed
symbol positions in symbol-table order, which with gcc 14, and on our
6.6 pin already with gcc 13.3, differs from the kernel's order {[}54{]}.
A \emph{data and addend} fault names the right entity at the wrong
offset {[}79{]}. A \emph{scope} fault leaves changed code out of effect,
because a function in \(F_\Delta\) is not replaced or a replaced
function lacks part of the change {[}100{]}. An \emph{eligibility and
state} fault gets the code right but the metadata that makes it take
effect wrong {[}71{]}. A \emph{body} fault changes an instruction that
no relocation touches. No coded defect is of this kind, but an operator
models it so that the blind spot can be measured.

\begin{longtable}[]{@{}
  >{\raggedright\arraybackslash}p{(\linewidth - 10\tabcolsep) * \real{0.1667}}
  >{\raggedright\arraybackslash}p{(\linewidth - 10\tabcolsep) * \real{0.1667}}
  >{\raggedright\arraybackslash}p{(\linewidth - 10\tabcolsep) * \real{0.1667}}
  >{\raggedright\arraybackslash}p{(\linewidth - 10\tabcolsep) * \real{0.1667}}
  >{\raggedright\arraybackslash}p{(\linewidth - 10\tabcolsep) * \real{0.1667}}
  >{\raggedright\arraybackslash}p{(\linewidth - 10\tabcolsep) * \real{0.1667}}@{}}
\caption{Fault classes, the number of the 123 coded kpatch defects in
each, a real defect, the operators that model the class, and the check
expected to detect it. Other covers defects that stop the build or lie
in kpatch-build's driver scripts.}\tabularnewline
\toprule\noalign{}
\begin{minipage}[b]{\linewidth}\raggedright
Class
\end{minipage} & \begin{minipage}[b]{\linewidth}\raggedright
Condition
\end{minipage} & \begin{minipage}[b]{\linewidth}\raggedright
Defects
\end{minipage} & \begin{minipage}[b]{\linewidth}\raggedright
Real defect
\end{minipage} & \begin{minipage}[b]{\linewidth}\raggedright
Operators
\end{minipage} & \begin{minipage}[b]{\linewidth}\raggedright
Expected detector
\end{minipage} \\
\midrule\noalign{}
\endfirsthead
\toprule\noalign{}
\begin{minipage}[b]{\linewidth}\raggedright
Class
\end{minipage} & \begin{minipage}[b]{\linewidth}\raggedright
Condition
\end{minipage} & \begin{minipage}[b]{\linewidth}\raggedright
Defects
\end{minipage} & \begin{minipage}[b]{\linewidth}\raggedright
Real defect
\end{minipage} & \begin{minipage}[b]{\linewidth}\raggedright
Operators
\end{minipage} & \begin{minipage}[b]{\linewidth}\raggedright
Expected detector
\end{minipage} \\
\midrule\noalign{}
\endhead
\bottomrule\noalign{}
\endlastfoot
Binding & 2 & 20 & c608faf (position from symbol-table order) &
redirect, swap, sympos, sibling, stalebind & Binding check;
stale-binding check \\
Data and addend & 2 & 19 & f5f5479 (addend sign) & addend & Binding
check \\
Scope & 1, 2 & 7 & 0f55624 (data change not reported); the openEuler
\texttt{.part} case (Section 5.1) & dropcall, dropentry & Binding check
(dropped call); scope check (dropped entry) \\
Eligibility and state & 4 & 3 & b13aca7 (callback pointer) & none &
Eligibility check reports presence \\
Body & 3 & 0 & none & constant & Immediate check \\
Other (stops the build, or tool plumbing) & none & 74 & 6571f2a & none &
The build itself \\
\end{longtable}

\subsection{The checks}\label{the-checks}

LPFid compares a livepatch module with an independent compile of the
same patched source. The scope check tests condition 1, the binding
check condition 2, and a stale-binding check covers one case the binding
check cannot see. Each check sees only the module, the compiled objects
and the kernel image, never whether or where a fault was injected, and
is judged by the faults it misses and the false alarms it raises
{[}27{]}.

\subsubsection{Scope check}\label{scope-check}

The scope check asks whether every function the fix changes is in the
module's table of replaced functions. The difficulty is \(F_\Delta\). An
ordinary compile of the patched source changes more functions than the
fix does, because every function that embeds a line number the fix moves
changes too. The check therefore compiles each object the fix touches
three times, with the vendor's compiler and configuration (Fig. 3).
\(O\) is compiled from the unpatched source and \(P\) from the patched
source. \(L\) is compiled from the patched source with \texttt{\#line}
directives that give every unchanged line its original number. The
directives are written by \texttt{fix-patch-lines} from klp-build.
\(F_\Delta\) is the set of functions whose code differs between \(O\)
and \(L\), and \(F_M\) is read from the module's table
(\texttt{.kpatch.funcs} for kpatch, the \texttt{klp\_func} array for
klp-build).

\begin{figure}
\centering
\includegraphics[width=1\linewidth,height=\textheight,keepaspectratio,alt={The scope check. Three compiles of each touched object give the functions the fix changes, and the module's table gives the functions it replaces. A function left out is classed and, if it is a candidate, examined further.}]{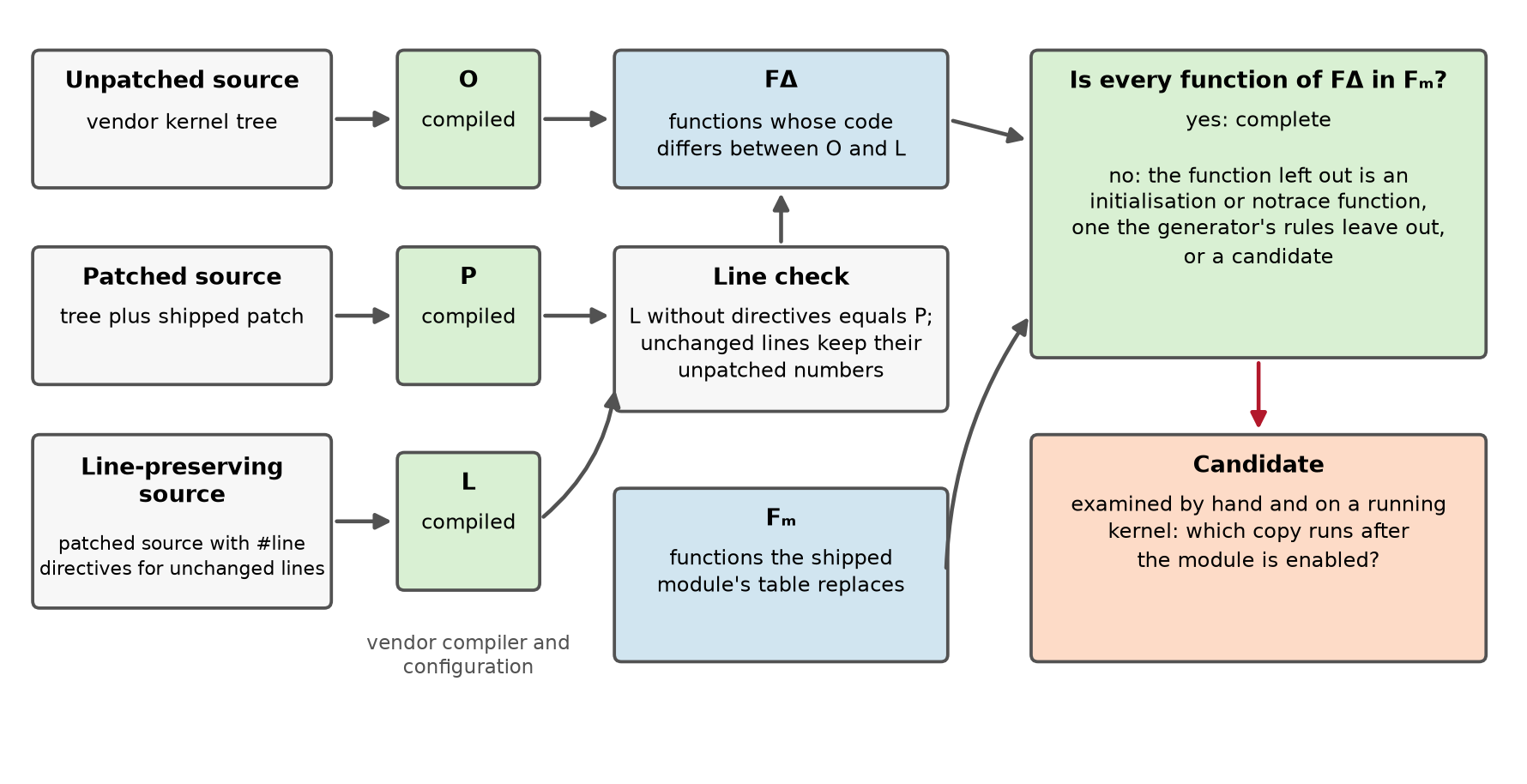}
\caption{The scope check. Three compiles of each touched object give the
functions the fix changes, and the module's table gives the functions it
replaces. A function left out is classed and, if it is a candidate,
examined further.}
\Description{The scope check. Three compiles of each touched object give the functions the fix changes, and the module's table gives the functions it replaces. A function left out is classed and, if it is a candidate, examined further.}
\end{figure}

A function in \(F_\Delta\) but not in \(F_M\) is an initialisation or
exit function, which cannot be patched, a \texttt{notrace} function, a
function that the generator's documented rules leave out, or a
candidate. A candidate is triaged (Section 4.2) and, where the vendor's
kernel boots in our virtual machines, examined on a running kernel.

\subsubsection{Binding check}\label{binding-check}

The binding check compares, function by function, the relocations of
each replacement function in the module with those of the same function
in a reference object. Each relocation becomes a pair of its type and
its target, and the pairs are compared in offset order. The check needs
no exploit, reproducer or kernel boot.

A module and its reference come from different build steps, so one
target can be named in different ways. Eight rules remove these
differences of naming and nothing else, much as patch presence tests set
aside addresses that change between builds {[}93{]}. They strip the
symbol position, which is checked separately, replace compiler-numbered
suffixes, turn a section symbol plus an offset into the symbol at that
offset, and compare a string target by its text. The offset into the
target stays part of the comparison, and there is no list of names to
ignore. Appendix A gives the rules and the pseudo-code.

For modules we built, the reference is kpatch-build's own patched
objects, which share the compiler run with the module but not the diff
step where generator faults arise, or a compile outside the generator.
For shipped modules it is a compile of the touched objects from the
distribution's published patch.

\subsubsection{Stale-binding check}\label{stale-binding-check}

The binding check compares targets by name, so it cannot tell the
kernel's copy of a function from a copy of the same name that the module
carries. The stale-binding check flags a livepatch relocation that names
the kernel's copy of a function when the module defines its own copy and
does not replace the kernel's. Such a call runs the code that the
module's copy was meant to supersede.

\subsubsection{Other checks and
coverage}\label{other-checks-and-coverage}

Four further checks cover narrower cases. A position check resolves
every symbol position the way the kernel does and flags a copy from the
wrong source file (Appendix A). An immediate check compares the constant
operands that no relocation touches. An eligibility check reports
callbacks, shadow variables and other state that make a revert test
invalid. It reports condition 4 but is not scored, because no operator
injects that class. A behavioural check runs a probe written from the
fix before and after the patch is enabled.

A consistent binding verdict means that the compared relocations agree,
not that scope is complete, and a complete scope verdict means that
every changed function is replaced, not that each replacement binds
correctly. Neither check covers side tables such as
\texttt{\_\_ex\_table} or \texttt{\_\_jump\_table}, patch state, or
kernels built with link-time optimisation.

\section{Study design}\label{study-design}

The study combines a field comparison of shipped modules (RQ1) with
controlled experiments on generators and on injected faults (RQ2 to RQ4)
{[}87{]}. The archive gives the selection steps of each sample and the
operator site rules.

\subsection{Subjects}\label{subjects}

Table 3 lists the subjects by the role each plays.

\begin{longtable}[]{@{}
  >{\raggedright\arraybackslash}p{(\linewidth - 4\tabcolsep) * \real{0.3333}}
  >{\raggedright\arraybackslash}p{(\linewidth - 4\tabcolsep) * \real{0.3333}}
  >{\raggedright\arraybackslash}p{(\linewidth - 4\tabcolsep) * \real{0.3333}}@{}}
\caption{Subjects of the study and the role of each.}\tabularnewline
\toprule\noalign{}
\begin{minipage}[b]{\linewidth}\raggedright
Subjects
\end{minipage} & \begin{minipage}[b]{\linewidth}\raggedright
Role
\end{minipage} & \begin{minipage}[b]{\linewidth}\raggedright
Size
\end{minipage} \\
\midrule\noalign{}
\endfirsthead
\toprule\noalign{}
\begin{minipage}[b]{\linewidth}\raggedright
Subjects
\end{minipage} & \begin{minipage}[b]{\linewidth}\raggedright
Role
\end{minipage} & \begin{minipage}[b]{\linewidth}\raggedright
Size
\end{minipage} \\
\midrule\noalign{}
\endhead
\bottomrule\noalign{}
\endlastfoot
Shipped modules of Amazon Linux 2023 & Depth: every package, two
architectures & 135 package names per architecture, kernels 6.1, 6.12,
6.18 \\
Shipped modules of RHEL 9 & The most deployed kpatch-built livepatches &
98 releases on 27 kernels, 71 with a module \\
Shipped modules of RHEL 10 & The second generator (klp-build) & 16
releases on two kernels \\
Shipped modules of openEuler & Cumulative hotpatches, two architectures
& 65 hotpatches on 9 kernels, 4.19 to 6.6, each for x86-64 and
AArch64 \\
Shipped modules of OpenAnolis 7.7 & Oldest compiler (gcc 4.8.5) & 39
packages, kernel 4.19.91 \\
Shipped modules of Ubuntu 22.04 & A subscription service, two kernel
lines & 44 modules served for 64 kernels, 5.15 and 6.8 \\
Ksplice updates of Oracle Linux 9 & A second replacement mechanism,
paired with RHEL 9 & 181,860 updates for 441 kernel builds of the Red
Hat compatible kernel (RHCK) 5.14 and the Unbreakable Enterprise Kernel
(UEK) 7 and 8; 192 paired with RHEL 9 \\
Ksplice updates for Ubuntu 22.04 & The same mechanism, paired with
Ubuntu's livepatches & 488 units: 288 on the kernels Ubuntu's
livepatches were scored on, 200 drawn from the rest \\
Shipped modules of SUSE Linux Enterprise 15 SP6 and SP7 & A source-level
generator (klp-ccp) & 766 units, 708 with a fix, on 60 kernels \\
Real fixes from three stable branches & Generator output under control &
150 drawn fixes, 123 modules \\
Real fixes from Linux 6.19 & klp-build output & 80 fixes, 70 modules \\
Fixture modules & Design set only & 78 modules \\
Stable fix pools & How often fixes meet the clone rule & 2,445 fixes \\
kpatch history & Real generator defects & 123 coded defects, 34
replayable on x86-64 \\
\end{longtable}

\emph{Shipped modules.} We study the distributions that publish each
livepatch module together with the source a reference can be built from,
and three whose modules we collected through subscriptions, Ubuntu, SUSE
and Oracle. Amazon Linux 2023 publishes one package per kernel build.
RHEL and openEuler publish cumulative releases, and each release counts
as a shipped module because systems that have not updated still run it.
RHEL 9, openEuler and Ubuntu build with kpatch-build, RHEL 10 with a
backport of klp-build and SUSE with klp-ccp. Oracle's Ksplice updates
are sets of kernel objects with a patch record for each replaced
function rather than livepatch modules {[}2, 68{]}, and a scored Oracle
unit is a Ksplice update for a CVE that the RHEL or Ubuntu livepatch for
the same kernel also fixes. Each reference is built from the vendor's
source with the vendor's configuration, full build command and compiler.
Every release in a frame is scored, and a release whose reference cannot
be built stays in the denominator with its cause. Appendix C gives the
collection, frames, references and validation of each corpus.

\emph{Real fixes.} The fixes for the experiments come from the kernel
CNA's CVE records, which name the fixing commit of each CVE on every
stable branch {[}45, 46{]}. We used three stable branches at fixed
releases, 6.1.119, 6.6.47 and 6.12.51, built with gcc 13.3.0. A fix is
eligible when it was released on the branch after the pin, for a bug
present in the pin. It must also modify only \texttt{.c} files that the
pin's configuration compiles, apply cleanly, and touch at most two files
and three functions. Most kernel fixes touch a single file {[}76{]}. Per
branch we drew 40 eligible fixes and 10 larger ones with a fixed seed.
kpatch-build v0.9.11 built a module for 123 of the 150, and refused the
other 27 with a message. For klp-build we drew fixes the same way from
the 6.19 stable releases.

\emph{Fixture modules.} The 78 fixture modules are the kernel's
livepatch samples and selftests and modules built from kpatch's
integration tests. The rules of the binding check were set on them, so
they serve as a design set and never to estimate performance.

\subsection{RQ1: shipped modules}\label{rq1-shipped-modules}

For each shipped module we compile the reference from the package's own
patch with the vendor's configuration and the compiler release named in
the kernel image, and run the scope, binding and stale-binding checks. A
candidate omission is confirmed on a running kernel. We boot the
distribution's own kernel under KVM with the shipped module and a small
test module that calls the functions concerned, and the function-graph
tracer records which copy of each function runs before and after the
patch is enabled.

Every Ksplice and SUSE candidate, and every partial unit that leaves a
function out, is triaged. We apply the fix's patches one at a time to
the unit's source and map every changed line, at its position in the
patched source, to its function through the reference's debug
information. A function that holds no changed line and inlines no
changed function differs from the update only in code generation. For a
function that does, we ask whether the running kernel can still reach
its old copy. For Ksplice, Oracle's client applies every update served
for the kernel of the first unit of each group that shares a fix, and
the entry of each left-out function is read from kernel memory. SUSE's
livepatches fix functions through copies, so for SUSE the evidence is
the callers of the old copy. We read them in the reference objects, in
the call instructions of every affected shipped kernel and in the source
of the releases no longer served, together with SUSE's livepatch sources
and the CVE records. A sample is run on SUSE's own kernels under KVM,
with programs that trigger the paths concerned.

\subsection{RQ2: generators}\label{rq2-generators}

\emph{The clone rule.} We test the rule behind the shipped omission in
four ways. We run upstream kpatch's diff step on the shipped module's
objects, and we give Amazon's own kpatch-build four one-line synthetic
fixes that change only the body clone of a function GCC splits. For each
of the 2,445 fixes in the pools of our pins, we compile the changed
objects with and without the fix and record whether it changes a
\texttt{.part} clone with its own ftrace entry while the parent stays
the same. We build each such fix with its pin's generator. We also run
klp-build and Xen's livepatch-build-tools on the same shape and read the
Ksplice updates for the shipped fixes of this shape.

\emph{Releases of one generator.} We rebuild the drawn fixes with
kpatch-build releases that bracket two known defect fixes {[}54, 72{]},
and root-cause every module a check flags.

\emph{Historical defects.} We replay the 34 coded kpatch defects that
apply to x86-64 by building kpatch's diff step without each fix and
running it on the objects of 131 real fixes. Where its output differs
from the fixed tool's, we build the full module with the defective tool
and score it.

\subsection{RQ3 and RQ4: signals, checks and injected
faults}\label{rq3-and-rq4-signals-checks-and-injected-faults}

\emph{Kernel signals.} We load each module into its kernel in a virtual
machine and count it as accepted when it loads, \texttt{enabled} reads 1
and the transition completes within 60 seconds {[}47{]}. A load error,
an oops or a transition that never completes is a loud failure and
counts as detected. As an existing check from outside the toolchain we
run the patch presence test PS3 {[}96{]} with its published code.

\emph{Injected faults.} The operators of Table 2 edit the built module,
so no kernel is rebuilt per fault. From each of the 123 real-fix modules
we draw up to ten sites per operator with a fixed seed. A mutant that is
byte-identical to its parent is discarded {[}35{]}, and an edit that
changes bytes but not behaviour still counts as detected, because the
definition is structural. One drawn mutant edits an
alternative-instruction section that no code refers to, so it changes no
compared function and is left out, which leaves 5,383 of the 5,384. The
\texttt{dropentry} operator, the injected form of the shipped omission,
deletes one entry from the table of replaced functions and keeps the
function's code.

\emph{False alarms and held-out data.} A false alarm is an alarm on a
module built from an unmodified fix that root-cause analysis finds
correctly delivered. The rules of the binding check were set on the
fixtures, the real fixes and 30 Amazon packages per architecture.
Detection and false alarms on data no rule was set on come from two
further Amazon samples. The held-out draw holds 30 packages per
architecture, and the census every remaining package name. Both were
scored with checkers fixed before any of their packages was opened.
Amazon ships one fix in many kernel builds, so the unit of evidence is
the fix, and a fix counts as alarming when any of its modules alarms.

\emph{Metrics.} The detection rate of a check is the share of
non-equivalent faults it reports, and the false-alarm rate is the share
of unmodified modules it alarms on. Tables and figures give Wilson 95\%
intervals {[}86{]}. Modules of one package are not independent, so the
Amazon samples also count rates per distinct fix, and two checks are
compared on the same mutants by their discordant counts.

\subsection{Controls and testbeds}\label{controls-and-testbeds}

Each check runs with controls. A module given another fix's references
must fail the binding check, a module passed through the mutation path
without an edit must keep its verdict, and a module with one table entry
removed must be reported incomplete by the scope check. Each build
starts from a clean source tree.

Builds and static checks ran on x86-64 servers with KVM (Intel Xeon Gold
5218 and Xeon Silver 4216), running-kernel checks on KVM guests of the
distributions' own kernels, AArch64 kernels under QEMU emulation, and
the AArch64 references on an Amazon Web Services Graviton2 instance. The
Oracle updates were read on an Oracle Cloud instance.

\section{Results}\label{results}

\subsection{RQ1: Do shipped livepatches put their fix into
effect?}\label{rq1-do-shipped-livepatches-put-their-fix-into-effect}

Table 4 gives the verdicts of the scope check on every shipped module
that could be judged, and Fig. 4 the rates. Of the 681 module rows that
could be judged, 13 leave a changed function out. Four are openEuler
hotpatches, whose disclosure is complete, and nine are releases of two
livepatches under coordinated disclosure, whose distributions are not
broken out while those disclosures are open. Counted by fix and
distribution, the 13 rows are three livepatches, because cumulative
releases carry one fix forward. In 31 of the 41 judged Ubuntu rows the
fix of at least one listed CVE could not be identified from the kernel
changelog, and the row is judged on the fixes that were.

\begin{longtable}[]{@{}
  >{\raggedright\arraybackslash}p{(\linewidth - 8\tabcolsep) * \real{0.2000}}
  >{\raggedright\arraybackslash}p{(\linewidth - 8\tabcolsep) * \real{0.2000}}
  >{\raggedright\arraybackslash}p{(\linewidth - 8\tabcolsep) * \real{0.2000}}
  >{\raggedright\arraybackslash}p{(\linewidth - 8\tabcolsep) * \real{0.2000}}
  >{\raggedright\arraybackslash}p{(\linewidth - 8\tabcolsep) * \real{0.2000}}@{}}
\caption{The scope check on shipped modules. Judged rows are complete or
leave a changed function out; they include the units that the scope
check flags and Table 6 closes. Per-distribution counts of rows that
leave a function out are withheld. Partial rows change a header outside
the touched directories, and those that leave a function out are triaged
in Table 6. Not scored are packages whose kernel source cannot be
obtained or whose reference does not compile, and releases that ship no
module. The Oracle row counts Ksplice updates, which are not modules, so
it is not pooled; its 10 not scored units have no RHEL fix file to pair
with.}\tabularnewline
\toprule\noalign{}
\begin{minipage}[b]{\linewidth}\raggedright
Corpus
\end{minipage} & \begin{minipage}[b]{\linewidth}\raggedright
Module rows
\end{minipage} & \begin{minipage}[b]{\linewidth}\raggedright
Judged
\end{minipage} & \begin{minipage}[b]{\linewidth}\raggedright
Partial (header)
\end{minipage} & \begin{minipage}[b]{\linewidth}\raggedright
Not scored
\end{minipage} \\
\midrule\noalign{}
\endfirsthead
\toprule\noalign{}
\begin{minipage}[b]{\linewidth}\raggedright
Corpus
\end{minipage} & \begin{minipage}[b]{\linewidth}\raggedright
Module rows
\end{minipage} & \begin{minipage}[b]{\linewidth}\raggedright
Judged
\end{minipage} & \begin{minipage}[b]{\linewidth}\raggedright
Partial (header)
\end{minipage} & \begin{minipage}[b]{\linewidth}\raggedright
Not scored
\end{minipage} \\
\midrule\noalign{}
\endhead
\bottomrule\noalign{}
\endlastfoot
Amazon Linux 2023, held-out draw & 119 & 107 & 3 & 9 \\
Amazon Linux 2023, census & 256 & 220 & 7 & 29 \\
RHEL 9 (kpatch-build) & 98 & 56 & 9 & 33 \\
RHEL 10 (klp-build) & 16 & 14 & 0 & 2 \\
openEuler, x86-64 & 65 & 49 & 11 & 5 \\
OpenAnolis 7.7 & 39 & 39 & 0 & 0 \\
Ubuntu 22.04 (kpatch-build) & 44 & 41 & 0 & 3 \\
SUSE Linux Enterprise 15 SP6 and SP7 (klp-ccp) & 766 & 155 & 496 &
115 \\
Oracle Linux 9 (Ksplice updates, paired with RHEL 9) & 192 & 174 & 8 &
10 \\
\end{longtable}

\begin{figure}
\centering
\includegraphics[width=1\linewidth,height=\textheight,keepaspectratio,alt={Share of shipped modules that leave a changed function out, for openEuler, for the other five distributions pooled and for all, over the rows that are complete or leave a function out. Per-distribution counts are withheld. The Wilson 95\% intervals describe these rows only and are not rates for a distribution, because the rows of one distribution repeat one fix.}]{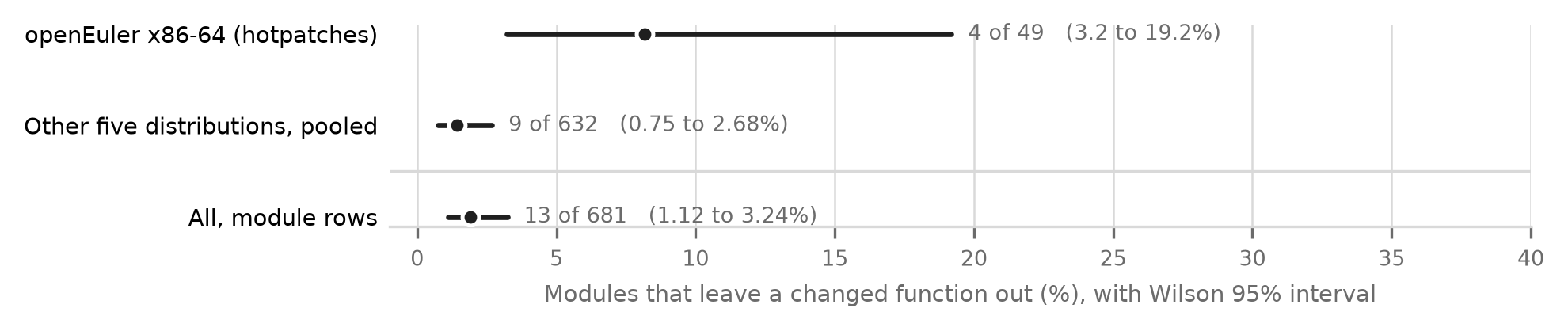}
\caption{Share of shipped modules that leave a changed function out, for
openEuler, for the other five distributions pooled and for all, over the
rows that are complete or leave a function out. Per-distribution counts
are withheld. The Wilson 95\% intervals describe these rows only and are
not rates for a distribution, because the rows of one distribution
repeat one fix.}
\Description{Share of shipped modules that leave a changed function out, for openEuler, for the other five distributions pooled and for all, over the rows that are complete or leave a function out. Per-distribution counts are withheld. The Wilson 95\% intervals describe these rows only and are not rates for a distribution, because the rows of one distribution repeat one fix.}
\end{figure}

\emph{Three shipped omissions.} Table 5 lists the one whose disclosure
is complete, and the two withheld livepatches have the same shape. Each
has the shape of Fig. 1. In the left-out function the fix changes only a
body clone with its own ftrace entry, and the module carries that clone
without naming it in its table (Section 5.2). The openEuler table of 13
functions names neither piece of \texttt{padata\_free\_shell}.

\begin{longtable}[]{@{}
  >{\raggedright\arraybackslash}p{(\linewidth - 10\tabcolsep) * \real{0.1765}}
  >{\raggedright\arraybackslash}p{(\linewidth - 10\tabcolsep) * \real{0.0588}}
  >{\raggedright\arraybackslash}p{(\linewidth - 10\tabcolsep) * \real{0.1765}}
  >{\raggedright\arraybackslash}p{(\linewidth - 10\tabcolsep) * \real{0.1765}}
  >{\raggedright\arraybackslash}p{(\linewidth - 10\tabcolsep) * \real{0.2353}}
  >{\raggedright\arraybackslash}p{(\linewidth - 10\tabcolsep) * \real{0.1765}}@{}}
\caption{Shipped security livepatches that leave part of their fix out.
Two further livepatches of the same shape are under coordinated
disclosure, and their details are withheld from this version. Dates are
from the vendor's public release records.}\tabularnewline
\toprule\noalign{}
\begin{minipage}[b]{\linewidth}\raggedright
Livepatch
\end{minipage} & \begin{minipage}[b]{\linewidth}\raggedright
Rows
\end{minipage} & \begin{minipage}[b]{\linewidth}\raggedright
Fix
\end{minipage} & \begin{minipage}[b]{\linewidth}\raggedright
Function left out
\end{minipage} & \begin{minipage}[b]{\linewidth}\raggedright
Clone (compiler)
\end{minipage} & \begin{minipage}[b]{\linewidth}\raggedright
Shipped
\end{minipage} \\
\midrule\noalign{}
\endfirsthead
\toprule\noalign{}
\begin{minipage}[b]{\linewidth}\raggedright
Livepatch
\end{minipage} & \begin{minipage}[b]{\linewidth}\raggedright
Rows
\end{minipage} & \begin{minipage}[b]{\linewidth}\raggedright
Fix
\end{minipage} & \begin{minipage}[b]{\linewidth}\raggedright
Function left out
\end{minipage} & \begin{minipage}[b]{\linewidth}\raggedright
Clone (compiler)
\end{minipage} & \begin{minipage}[b]{\linewidth}\raggedright
Shipped
\end{minipage} \\
\midrule\noalign{}
\endhead
\bottomrule\noalign{}
\endlastfoot
openEuler 22.03 LTS SP4 hotpatch, ACC-1-3 to ACC-1-6, kernel
5.10.0-216.0.0.115 & 4 & CVE-2025-21727, use-after-free in padata; adds
\texttt{synchronize\_rcu()} {[}8{]} & \texttt{padata\_free\_shell} &
\texttt{padata\_free\_shell.part.0} (GCC 10.3.1) & 18 Apr 2025 to 25 Nov
2026; corrected in ACC-1-7 \\
\end{longtable}

On each vendor's own kernel under KVM, the shipped module loads, reports
\texttt{enabled} and completes its transition. Ftrace redirects the
functions the table names, such as \texttt{padata\_replace}, while the
kernel still enters its own unfixed clone, so only the part of each fix
in a replaced function runs. That clone lacks the fix's instructions.
For one of the other two livepatches the path was also driven on the
hardware it needs, and each call ran the kernel's clone and none the
module's. The openEuler security team confirmed the omission, and its
corrected hotpatch ACC-1-7 (advisory openEuler-HotPatchSA-2026-1000)
adds \texttt{padata\_free\_shell} to the table, so that the call reaches
the fixed code on the same kernel.

Each omission is confined to its fix. Every openEuler release from
ACC-1-3 carries it, and these four are the only ones of the 60 scored
x86-64 hotpatches that leave a function out. The same holds for the
other two livepatches, whose rows come from one fix each and are the
only rows of their distributions that meet the clone precondition.

\begin{quote}
\textbf{Finding 1.} Of the 681 shipped livepatch modules that could be
judged, 668 put their fix into effect. The other 13 are releases of
three security livepatches, the openEuler hotpatch and two withheld
ones, that leave a changed clone out of their table, so that part of the
fix never runs.
\end{quote}

On AArch64 the openEuler hotpatch fails differently, as the openEuler
team identified. The clone there has no patchable entry, so kpatch marks
the wrapper changed and replaces it, but the replaced wrapper reaches
the clone through a relocation that names the kernel's own copy and
still runs the unfixed body. The scope and binding checks pass this
build, because the wrapper is replaced and both copies of the clone
share a name. The stale-binding check was designed on the AArch64 builds
of ACC-1-5 and ACC-1-6, and it flags both and none of the other 4,411
unmodified modules of its design set. On 108 further openEuler modules
it flags only the AArch64 builds of ACC-1-3 and ACC-1-4, which call the
same unfixed clone, and it raises no alarm on the 71 RHEL 9 and 38
Ubuntu modules.

\begin{quote}
\textbf{Finding 2.} On AArch64 the openEuler hotpatch fails a second
way. Its replaced wrapper calls the kernel's unfixed clone, which the
scope and binding checks cannot see and the stale-binding check flags.
\end{quote}

For the other two livepatches, the vendors' advisories list the CVE as
fixed for the affected kernels, so for as long as each fault shipped, a
system that tracked these advisories counted the vulnerability as fixed.

\begin{quote}
\textbf{Finding 3.} The openEuler omission shipped for 586 days before
it was corrected, and the two withheld omissions were still shipping on
29 November 2026, after their advisories listed the CVE as fixed.
\end{quote}

\emph{Ksplice and klp-ccp.} Ksplice compares object code, so a changed
clone is a changed function. Of the 396,955 functions that the 181,804
readable Oracle updates replace, 15,211 are clones such as
\texttt{.part.0} or \texttt{.isra.0}. klp-ccp fixes a changed function
through a copy that replaced functions call (Section 2.3), so a SUSE
livepatch can leave a changed function in place and still put the fix
into effect.

Of the 192 Oracle Linux 9 units paired with RHEL 9, 164 are complete, 10
are candidates, 8 change a header outside the touched directories and 10
have no RHEL fix to pair with. Of the 288 Ksplice for Ubuntu units in
frame A, 234 are complete, 36 are candidates, 7 change a header and 11
could not be scored. Of the 200 in frame B, 93 are complete, 15 are
candidates, 9 change a header and 83 could not be scored, 75 of them
because no fixing commit could be identified. Both frame controls
passed. Of the 766 SUSE units, 77 are complete, 78 are candidates, 496
change a header, 53 have no reference build and 62 could not be scored,
and no module has a stale binding. SUSE's livepatches are cumulative, so
a unit carries every fix since its kernel's release, and one fix that
changes a shared header places the whole unit in the header group.

Table 6 gives the reason each candidate, and each partial unit that
leaves a function out, is complete or not (Section 4.2). SUSE's own
kernels under KVM agree (Appendix C).

\begin{longtable}[]{@{}
  >{\raggedright\arraybackslash}p{(\linewidth - 2\tabcolsep) * \real{0.5000}}
  >{\raggedright\arraybackslash}p{(\linewidth - 2\tabcolsep) * \real{0.5000}}@{}}
\caption{Triage of the units that the scope check flags and of the
partial units that leave a function out, for SUSE, Ksplice for Ubuntu
and Oracle Linux 9 paired with RHEL 9 together. Each unit counts under
the last reason needed to close it, in the order of the rows. A change
from outside the claimed fix comes from a commit that the CVE record
does not name, such as a prerequisite or a later refactor that the
vendor's kernel tags with the same CVE, or from a livepatch's own
adaptation of the fix.}\tabularnewline
\toprule\noalign{}
\begin{minipage}[b]{\linewidth}\raggedright
Triage outcome
\end{minipage} & \begin{minipage}[b]{\linewidth}\raggedright
Triaged units
\end{minipage} \\
\midrule\noalign{}
\endfirsthead
\toprule\noalign{}
\begin{minipage}[b]{\linewidth}\raggedright
Triage outcome
\end{minipage} & \begin{minipage}[b]{\linewidth}\raggedright
Triaged units
\end{minipage} \\
\midrule\noalign{}
\endhead
\bottomrule\noalign{}
\endlastfoot
No left-out function holds or inlines a changed line & 43 \\
The changed function is replaced, reached through replaced code, or
replaced by another update & 134 \\
The changed function is the module's init or exit function & 7 \\
The vendor's own form of the fix & 77 \\
The change comes from outside the claimed fix & 265 \\
The fault the fix closes has no path in the vendor's kernel & 121 \\
Not complete, a changed function is left out & 1 \\
Triaged units (candidates + partial) & 648 (139 + 509) \\
\end{longtable}

In the largest group the left-out functions change only through commits
that the CVE record does not name, such as the rest of a series that the
vendor's kernel tags with one CVE. The other units close because the
running kernel reaches the left-out function only through replaced code,
because the vendor's own form of the fix keeps it in effect, or because
the fault has no path in the vendor's kernel. Appendix C gives the
commits behind each reason and an example of each.

One unit leaves part of its fix out. It replaces most of the functions
the fix changes but not one that the fix changes in the same way, and on
the running kernel that function is not redirected, so the path through
it still runs without the fix. Every unit we read for this fix, inside
and outside the triaged units, leaves the same function out.

\begin{quote}
\textbf{Finding 4.} Ksplice takes the functions it replaces from object
code, so its updates replace compiler clones, and klp-ccp fixes changed
functions through copies. The scope check therefore flags complete units
of both. Of the 648 flagged or partial units, 647 are complete. One
unit, for a withheld fix, leaves one changed function out.
\end{quote}

\emph{Bindings and instructions.} Among the shipped functions that the
binding check can judge, only the AArch64 openEuler builds bind a
reference to a different entity from the reference compile. The 5 RHEL
10 alarms and 14 of the Ubuntu ones name one target in two ways or keep
a line number, and in 19 Ubuntu modules the reference lacks a fix that
Canonical applied, so the differing functions are not judged. On x86-64
no constant operand differs (Appendix B).

\subsection{RQ2: Where do fidelity failures come
from?}\label{rq2-where-do-fidelity-failures-come-from}

\emph{The clone rule.} kpatch decides what a module replaces with three
rules:

\begin{enumerate}
\def\labelenumi{\arabic{enumi}.}
\tightlist
\item
  every clone of a function, such as \texttt{.part.0}, is a child of its
  parent;
\item
  a parent is marked changed only when a changed child has no ftrace
  entry of its own;
\item
  only parents get an entry in the table of replaced functions.
\end{enumerate}

So when a fix changes only a clone that has its own ftrace entry, the
clone is copied into the module and nothing replaces it. Current
upstream kpatch makes the same choice on the openEuler objects. It
reports the clone changed and writes a table that names only
\texttt{padata\_replace} {[}37{]}. An open kpatch issue reports the same
omission in another security module, and the change it proposes to
register such clones is not merged {[}5, 6{]}.

The rule is not specific to openEuler. Amazon's own kpatch-build built
the four synthetic fixes of Section 4.3 for both kernels without a
warning, and each of the eight modules carries the changed clone and an
empty table. Two of them, loaded on Amazon's 6.12.40 kernel, completed
their transition while the kernel kept calling its own clone. These
fixes are synthetic, so they show what the generator builds, not a fault
Amazon shipped.

Real fixes take this shape too. Of the 2,445 stable fixes in our pools,
13 change a \texttt{.part} clone with its own ftrace entry and leave its
parent unchanged. That is 0.53\% (95\% interval 0.31\% to 0.91\%), and
the 13 come from 8 distinct CVEs. The pools hold small fixes built with
gcc 13.3 (Section 4.1), so the share applies to that setting. Ten of
them lie on the kpatch pins. kpatch-build refused one at build time and
built the other nine, and every one of the nine leaves the changed clone
out of its table. In five of them the clone is the fix's only change, so
the table is empty. All nine loaded and reported \texttt{enabled}. One
of them is in our drawn sample, the fix for CVE-2026-89983, which
changes only \texttt{i2c\_del\_adapter.part.0}.

In what vendors ship, the shape is rare. It appears in 13 shipped
modules, 4 of the 60 openEuler hotpatches and 9 releases of the other
two livepatches, each time from a fix of Section 5.1.

Other generators handle the same shape differently (Table 7). klp-build
replaces the clone directly, as in three 6.19 fixes such as
CVE-2026-23467. Xen's livepatch-build-tools, a fork of kpatch, writes an
entry for every changed function, and Ksplice replaces the clone in
every update we read for the shipped fixes of this shape (Section 5.1).

\begin{longtable}[]{@{}
  >{\raggedright\arraybackslash}p{(\linewidth - 4\tabcolsep) * \real{0.3333}}
  >{\raggedright\arraybackslash}p{(\linewidth - 4\tabcolsep) * \real{0.3333}}
  >{\raggedright\arraybackslash}p{(\linewidth - 4\tabcolsep) * \real{0.3333}}@{}}
\caption{How generators handle a fix that changes only a function clone
with its own ftrace entry.}\tabularnewline
\toprule\noalign{}
\begin{minipage}[b]{\linewidth}\raggedright
Generator
\end{minipage} & \begin{minipage}[b]{\linewidth}\raggedright
Used by
\end{minipage} & \begin{minipage}[b]{\linewidth}\raggedright
A fix that changes only a \texttt{.part} clone
\end{minipage} \\
\midrule\noalign{}
\endfirsthead
\toprule\noalign{}
\begin{minipage}[b]{\linewidth}\raggedright
Generator
\end{minipage} & \begin{minipage}[b]{\linewidth}\raggedright
Used by
\end{minipage} & \begin{minipage}[b]{\linewidth}\raggedright
A fix that changes only a \texttt{.part} clone
\end{minipage} \\
\midrule\noalign{}
\endhead
\bottomrule\noalign{}
\endlastfoot
kpatch-build (openEuler 0.9.9, Amazon 0.9.10, RHEL 9 0.9.11, upstream) &
Amazon Linux, RHEL 9, openEuler, Ubuntu & Clone carried, no table
entry \\
klp-build (Linux 6.19) & RHEL 10 & Clone replaced \\
Xen livepatch-build-tools & Xen & Clone replaced \\
Ksplice & Oracle Linux, Ubuntu (Ksplice updates) & Clone replaced \\
\end{longtable}

\begin{quote}
\textbf{Finding 5.} All three omissions in shipped livepatch modules
come from one kpatch rule. A changed clone with its own ftrace entry is
copied into the module but never registered for replacement. About one
in 190 of the small stable fixes we sampled has this shape, and
kpatch-build left the clone out of all nine such modules it built.
klp-build, Xen's livepatch-build-tools and Ksplice replace the same
clone, so the omission is the choice of one rule and not a limit of live
patching.
\end{quote}

\emph{A wrong-copy binding.} For CVE-2026-43074 on the 6.6 pin (Fig. 5),
kpatch-build v0.9.10 binds the wrong one of two local objects named
\texttt{pwq\_cache}. The kernel has one in the file the fix changes and
one in the workqueue code, and v0.9.10 computed the copy's position from
symbol-table order, which lists them the other way round from the
kernel. The replaced function therefore frees the fix's objects into the
workqueue's cache. With slab consistency checks on, 64 rounds of
creating and closing an epoll file gave 128 frees into the wrong cache
in each of three runs, and none with v0.9.11. The build gave no warning.

\begin{figure}
\centering
\includegraphics[width=1\linewidth,height=\textheight,keepaspectratio,alt={CVE-2026-43074 on the 6.6.47 pin. kpatch-build v0.9.10 binds workqueue's pwq\_cache. v0.9.11 binds eventpoll's.}]{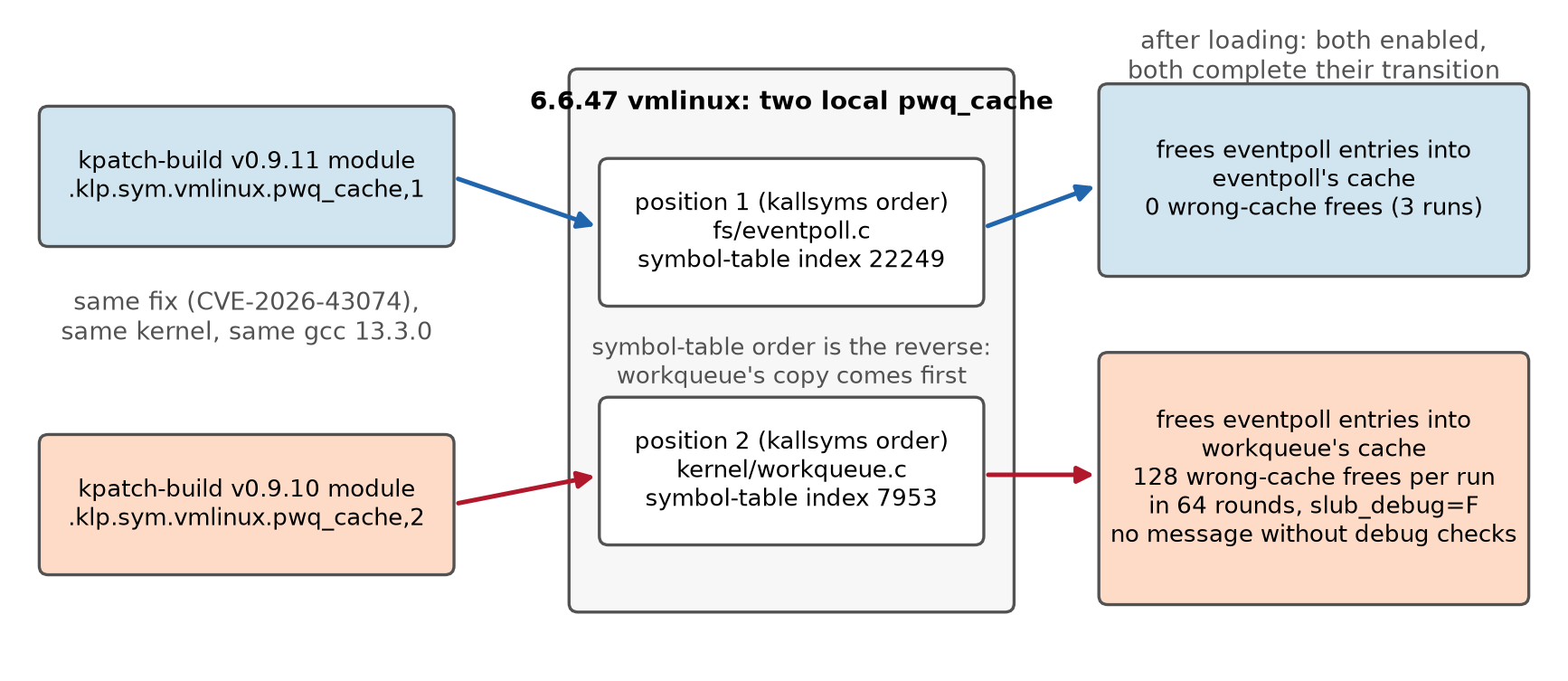}
\caption{CVE-2026-43074 on the 6.6.47 pin. kpatch-build v0.9.10 binds
workqueue's \protect\texttt{pwq\_cache}. v0.9.11 binds eventpoll's.}
\Description{CVE-2026-43074 on the 6.6.47 pin. kpatch-build v0.9.10 binds workqueue's pwq\_cache. v0.9.11 binds eventpoll's.}
\end{figure}

\emph{klp-build on its first release.} On Linux 6.19, klp-build built 70
of 80 fixes and reported each failure. In 15 of the 70 modules,
references point past the start of the string they should reach, by 1 to
224 bytes, because objtool computes string offsets as if each string
were aligned to 8 bytes while it writes them packed {[}73{]}. In the
module for CVE-2026-31521 the wrong references change the format of
kernel messages, so with the module loaded the kernel logs its livepatch
taint notice as ``TCH''. A second fault leaves a fix out of effect. The
fix for CVE-2026-31525 corrects the BPF interpreter
\texttt{\_\_\_bpf\_prog\_run}. The interpreter reaches its handlers
through \texttt{jumptable}, a static table of code addresses inside the
function. klp-build makes a replaced function use the kernel's copy of
each static local variable, and it exempts only a fixed list of names,
which lacks \texttt{jumptable}. The new function therefore dispatches
into the old body. The scope check flags this module, because
\texttt{jumptable} differs between the original and patched builds and
the module does not carry its own. A program that divides the most
negative 32-bit integer by 2 returned 0x40000000 before and after the
module reported ``patching complete'', and 0xC0000000 with a module
built with \texttt{jumptable} added to the list.

\begin{quote}
\textbf{Finding 6.} Both open generators also built wrong modules from
real fixes without a warning. kpatch-build v0.9.10 bound the wrong copy
of a local object, and the first release of klp-build wrote wrong string
offsets and left a replaced function dispatching through the old jump
table.
\end{quote}

\emph{Historical defects.} Of the 34 coded kpatch defects that apply to
x86-64, most can no longer fire on these kernels. Twenty come from tool
versions that cannot read the objects of 6.x kernels, twelve give the
same output as the fixed tool on 131 real fixes, and one stops the
build. Only the symbol-position defect behind \texttt{pwq\_cache}
changes a module, on two epoll fixes of the 6.6 pin, and each such
module binds the workqueue's copy, gives no warning, loads and reports
\texttt{enabled}.

\emph{A vendor's own form of a fix.} Not every omission comes from a
generator rule. The unit of Section 5.1 that leaves a function out does
so because the vendor's own version of the fix leaves that function
unchanged, in every unit for the fix we read.

\subsection{RQ3: Would today's signals and checks
notice?}\label{rq3-would-todays-signals-and-checks-notice}

\emph{Real faults.} The kernel accepted every real fault we loaded, from
the shipped modules to the modules we built (Table 8). We loaded 31 of
the 54 real-fault units, at least one for each fault, and each loaded,
reported \texttt{enabled} and completed its transition. The 23 not
loaded are further cumulative releases of the same shipped livepatches,
six synthetic Amazon modules and eight klp-build string-offset modules.
The unit that leaves a function out was installed without an error, the
CVE was listed as installed and the kernel was reported as updated,
while the left-out function still ran the old code.

\emph{Injected faults.} The kernel accepted 4,494 of 5,231 operator
mutants of the 120 real-fix modules that load cleanly (85.9\%, Fig. 6b).
It caught binding faults most often (27.8\%) and almost never an addend
or constant change (1.1\% and 0.8\%). All 30 \texttt{dropentry} mutants
we loaded were accepted.

\begin{figure}
\centering
\includegraphics[width=1\linewidth,height=\textheight,keepaspectratio,alt={(a) Share of mutants each check detects, per operator, with Wilson 95\% intervals; the fault class of each operator in brackets. (b) What the module loader and livepatch core did with the 5,231 operator mutants of the real-fix modules: a mutant that loaded, reported enabled and completed its transition was accepted silently.}]{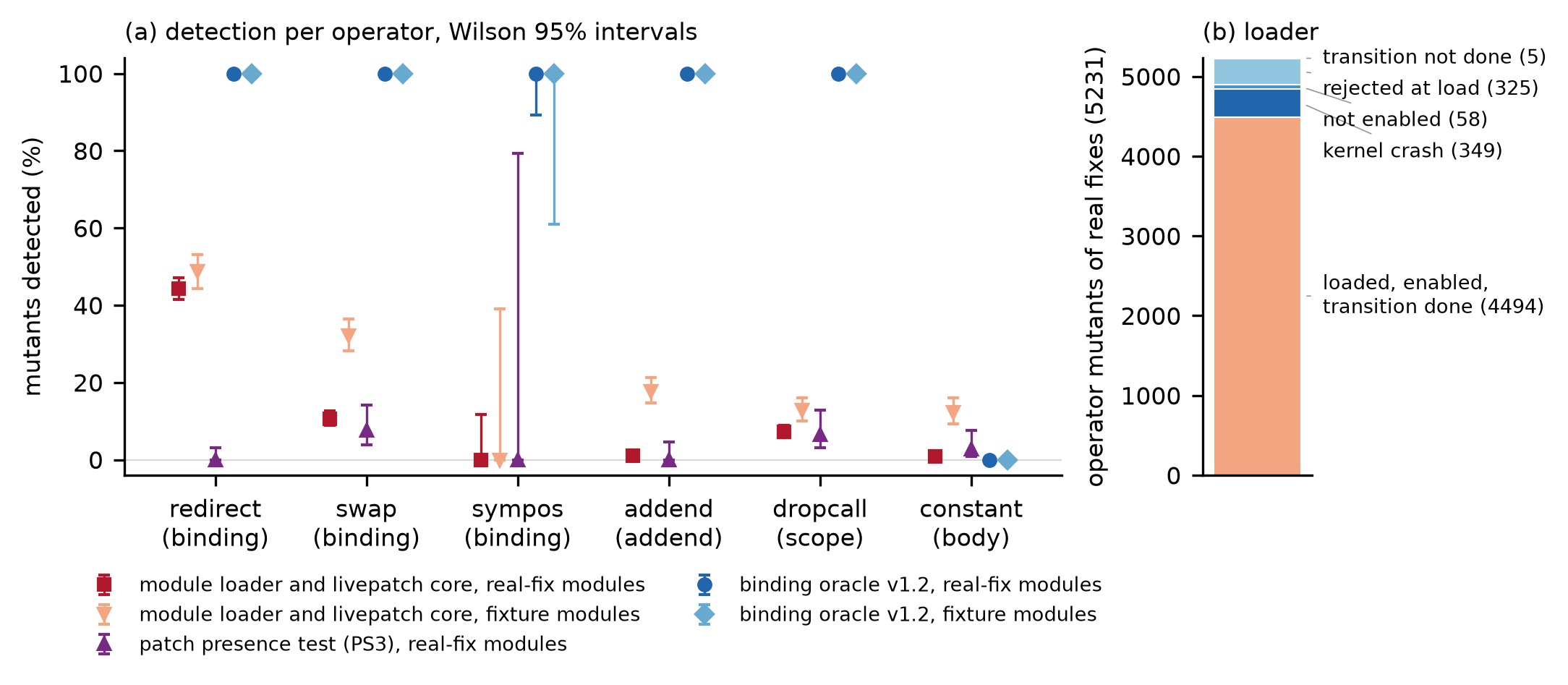}
\caption{(a) Share of mutants each check detects, per operator, with
Wilson 95\% intervals; the fault class of each operator in brackets. (b)
What the module loader and livepatch core did with the 5,231 operator
mutants of the real-fix modules: a mutant that loaded, reported
\protect\texttt{enabled} and completed its transition was accepted
silently.}
\Description{(a) Share of mutants each check detects, per operator, with Wilson 95\% intervals; the fault class of each operator in brackets. (b) What the module loader and livepatch core did with the 5,231 operator mutants of the real-fix modules: a mutant that loaded, reported enabled and completed its transition was accepted silently.}
\end{figure}

\emph{Example.} One accepted mutant left a security fix out of effect.
The fix for CVE-2024-57903 makes \texttt{SO\_REUSEPORT} fail on a
non-inet socket. With two call targets exchanged in its patched
function, the module loaded on the 6.1.119 pin and logged ``patching
complete'', yet a program that sets the option on a Unix socket still
succeeded, as on the unpatched kernel.

\begin{quote}
\textbf{Finding 7.} The kernel accepted every real fault and 85.9\% of
the injected ones. Each accepted module loaded, reported
\texttt{enabled} and completed its transition, so the three signals an
operator sees cannot tell a faithful livepatch from a faulty one.
\end{quote}

\emph{Existing checks.} kpatch-build's own checks let both the clone
omission and the \texttt{pwq\_cache} binding through, and a presence
test asks whether the fix's code is there, which holds for a livepatch
module even when the kernel never calls that code.

\begin{quote}
\textbf{Finding 8.} No existing check compares a module with its fix.
kpatch-build's checks run before the module exists, and the presence
test PS3, which was built to find a fix in a whole binary, judged 14 of
123 real-fix modules and caught 3.4\% of their mutants.
\end{quote}

\subsection{RQ4: What does a check against an independent compile catch,
and at what
cost?}\label{rq4-what-does-a-check-against-an-independent-compile-catch-and-at-what-cost}

\emph{Real faults.} Table 8 lists every real fault of the study and the
check that finds it. The binding check's verdict on klp-build output
carries less weight, because it also alarms on faithful klp-build
modules.

\begin{quote}
\textbf{Finding 9.} A comparison with an independent compile flags every
real fault the study found. The scope check flags every omission, the
binding and position checks every wrong target, and the stale-binding
check the AArch64 build. Most of these faults were found by the same
checks, and the stale-binding check was designed on the build it flags,
so this shows that the checks report these faults, not that they find
every fault.
\end{quote}

\begin{longtable}[]{@{}
  >{\raggedright\arraybackslash}p{(\linewidth - 12\tabcolsep) * \real{0.2083}}
  >{\raggedright\arraybackslash}p{(\linewidth - 12\tabcolsep) * \real{0.0833}}
  >{\raggedright\arraybackslash}p{(\linewidth - 12\tabcolsep) * \real{0.2708}}
  >{\raggedright\arraybackslash}p{(\linewidth - 12\tabcolsep) * \real{0.1042}}
  >{\raggedright\arraybackslash}p{(\linewidth - 12\tabcolsep) * \real{0.1042}}
  >{\raggedright\arraybackslash}p{(\linewidth - 12\tabcolsep) * \real{0.1042}}
  >{\raggedright\arraybackslash}p{(\linewidth - 12\tabcolsep) * \real{0.1250}}@{}}
\caption{Every real fault of the study, the strongest evidence that its
fix is not in effect, whether the kernel accepted it, and which check
finds it. Kernel accepts counts the modules accepted of those
loaded.}\tabularnewline
\toprule\noalign{}
\begin{minipage}[b]{\linewidth}\raggedright
Real fault
\end{minipage} & \begin{minipage}[b]{\linewidth}\raggedright
Modules
\end{minipage} & \begin{minipage}[b]{\linewidth}\raggedright
Evidence that the fix is not in effect
\end{minipage} & \begin{minipage}[b]{\linewidth}\raggedright
Kernel accepts
\end{minipage} & \begin{minipage}[b]{\linewidth}\raggedright
Scope
\end{minipage} & \begin{minipage}[b]{\linewidth}\raggedright
Binding
\end{minipage} & \begin{minipage}[b]{\linewidth}\raggedright
Other check
\end{minipage} \\
\midrule\noalign{}
\endfirsthead
\toprule\noalign{}
\begin{minipage}[b]{\linewidth}\raggedright
Real fault
\end{minipage} & \begin{minipage}[b]{\linewidth}\raggedright
Modules
\end{minipage} & \begin{minipage}[b]{\linewidth}\raggedright
Evidence that the fix is not in effect
\end{minipage} & \begin{minipage}[b]{\linewidth}\raggedright
Kernel accepts
\end{minipage} & \begin{minipage}[b]{\linewidth}\raggedright
Scope
\end{minipage} & \begin{minipage}[b]{\linewidth}\raggedright
Binding
\end{minipage} & \begin{minipage}[b]{\linewidth}\raggedright
Other check
\end{minipage} \\
\midrule\noalign{}
\endhead
\bottomrule\noalign{}
\endlastfoot
openEuler x86-64, clone left out & 4 & Running kernel calls the old
clone; vendor confirmed & 1 of 1 loaded & 4 of 4 & passes & \\
openEuler AArch64, call to the unfixed copy & 4 & Call relocation names
the kernel's clone; vendor confirmed & 4 of 4 loaded & passes (4
checked) & passes (2 checked) & stale-binding flags 4 of 4 \\
Two withheld livepatches, clone left out & 9 & Running kernel calls the
old clone & 3 of 3 loaded & 9 of 9 & passes & \\
A withheld unit, changed function left out & 1 & Running kernel does not
redirect the function & installed without error & 1 of 1 & not run & \\
kpatch-build v0.9.11, clone left out (real fixes) & 9 & Module table and
the kernel's list of patched functions & 9 of 9 & 9 of 9 & passes & \\
Amazon kpatch-build, clone left out (synthetic) & 8 & Running kernel
calls the old clone (2 loaded) & 2 of 2 loaded & 8 of 8 & passes & \\
kpatch-build v0.9.10, wrong \texttt{pwq\_cache} copy & 1 & Objects freed
into the wrong cache & yes & passes & passes & position check flags \\
klp-build 6.19, wrong string offsets & 15 & Wrong kernel messages (one
module); offsets in the rest & 7 of 7 loaded & passes & flags & \\
klp-build 6.19, jump table left behind & 1 & BPF result unchanged after
patching & yes & flags & flags & \\
kpatch-build without fix c608faf, wrong \texttt{pwq\_cache} copy
(replayed) & 2 & Module binds the workqueue's copy & 2 of 2 & passes &
passes & position check flags \\
\end{longtable}

\emph{Injected faults.} The operators edit what the checks compare, so
their detection rates are an upper bound and the informative results are
the misses. Against kpatch's own objects the binding check detects every
binding, addend and dropped-call mutant among the 5,383 operator mutants
of the real-fix modules (Table 9). The \texttt{dropentry} operator
injects the omission of Section 5.1 at scale. It deletes one entry from
a module's table and keeps the function's code. The scope check reports
every one of the 270 \texttt{dropentry} mutants whose deleted entry
named a function the fix changes, and none of the 89 whose entry named a
function the fix does not change. The binding verdict stays the same on
all 359.

\begin{longtable}[]{@{}
  >{\raggedright\arraybackslash}p{(\linewidth - 6\tabcolsep) * \real{0.2500}}
  >{\raggedright\arraybackslash}p{(\linewidth - 6\tabcolsep) * \real{0.2500}}
  >{\raggedright\arraybackslash}p{(\linewidth - 6\tabcolsep) * \real{0.2500}}
  >{\raggedright\arraybackslash}p{(\linewidth - 6\tabcolsep) * \real{0.2500}}@{}}
\caption{Detection rate per fault class on the operator mutants of the
real-fix modules, with Wilson 95\% intervals. The binding check is
scored on all 5,383 non-equivalent mutants, the kernel signals on the
5,230 non-equivalent mutants whose parent module loads cleanly, and PS3
on the mutants of the 14 modules it judged. The immediate check detects
all 1,111 body mutants, and the scope check scores the
\protect\texttt{dropentry} mutants, which are not in this table (text
below).}\tabularnewline
\toprule\noalign{}
\begin{minipage}[b]{\linewidth}\raggedright
Fault class
\end{minipage} & \begin{minipage}[b]{\linewidth}\raggedright
Kernel signals
\end{minipage} & \begin{minipage}[b]{\linewidth}\raggedright
Presence test (PS3)
\end{minipage} & \begin{minipage}[b]{\linewidth}\raggedright
Binding check
\end{minipage} \\
\midrule\noalign{}
\endfirsthead
\toprule\noalign{}
\begin{minipage}[b]{\linewidth}\raggedright
Fault class
\end{minipage} & \begin{minipage}[b]{\linewidth}\raggedright
Kernel signals
\end{minipage} & \begin{minipage}[b]{\linewidth}\raggedright
Presence test (PS3)
\end{minipage} & \begin{minipage}[b]{\linewidth}\raggedright
Binding check
\end{minipage} \\
\midrule\noalign{}
\endhead
\bottomrule\noalign{}
\endlastfoot
Binding & 27.8\% (26.0 to 29.7) & 3.5\% (1.8 to 6.8) & 100\%
(2,366/2,366) \\
Data and addend & 1.1\% (0.5 to 2.1) & 0.0\% (0.0 to 4.6) & 100\%
(771/771) \\
Scope (dropped call) & 7.1\% (5.8 to 8.8) & 6.5\% (3.2 to 12.8) & 100\%
(1,135/1,135) \\
Body & 0.8\% (0.4 to 1.6) & 2.7\% (0.9 to 7.6) & 0.0\% (0 of 1,111) \\
\end{longtable}

On the 5,230 of these mutants that are not equivalent to their parent,
the binding check and the kernel's signals disagree on 3,430. The check
detects 3,421 that the kernel accepted, and the kernel rejects 9 that
the check passes, all constant edits, which the immediate check detects.

\emph{False alarms.} On the Amazon packages no rule was set on, no fix
of the held-out draw alarmed and one census fix did, whose address is
written two ways (Table 10). klp-build writes some targets in another
form, so 5 of the 14 RHEL 10 modules alarm. Against a reference built
with a compiler one major version away, the check alarms on 18 of 33
unmodified modules (Fig. 7), so the reference must use the module's own
toolchain.

\begin{longtable}[]{@{}
  >{\raggedright\arraybackslash}p{(\linewidth - 8\tabcolsep) * \real{0.2000}}
  >{\raggedright\arraybackslash}p{(\linewidth - 8\tabcolsep) * \real{0.2000}}
  >{\raggedright\arraybackslash}p{(\linewidth - 8\tabcolsep) * \real{0.2000}}
  >{\raggedright\arraybackslash}p{(\linewidth - 8\tabcolsep) * \real{0.2000}}
  >{\raggedright\arraybackslash}p{(\linewidth - 8\tabcolsep) * \real{0.2000}}@{}}
\caption{False alarms and detection on Amazon packages no rule was set
on, scored against independent compiles.}\tabularnewline
\toprule\noalign{}
\begin{minipage}[b]{\linewidth}\raggedright
\end{minipage} & \begin{minipage}[b]{\linewidth}\raggedright
Held-out x86-64
\end{minipage} & \begin{minipage}[b]{\linewidth}\raggedright
Held-out AArch64
\end{minipage} & \begin{minipage}[b]{\linewidth}\raggedright
Census x86-64
\end{minipage} & \begin{minipage}[b]{\linewidth}\raggedright
Census AArch64
\end{minipage} \\
\midrule\noalign{}
\endfirsthead
\toprule\noalign{}
\begin{minipage}[b]{\linewidth}\raggedright
\end{minipage} & \begin{minipage}[b]{\linewidth}\raggedright
Held-out x86-64
\end{minipage} & \begin{minipage}[b]{\linewidth}\raggedright
Held-out AArch64
\end{minipage} & \begin{minipage}[b]{\linewidth}\raggedright
Census x86-64
\end{minipage} & \begin{minipage}[b]{\linewidth}\raggedright
Census AArch64
\end{minipage} \\
\midrule\noalign{}
\endhead
\bottomrule\noalign{}
\endlastfoot
Distinct fixes alarming & 0/45 {[}0, 0.079{]} & 0/39 {[}0, 0.090{]} &
1/53 & 0/51 \\
Edits detected (all operators) & 3,771/3,774 & 3,614/3,620 & 7,867/7,867
& 6,561/6,561 \\
\end{longtable}

\begin{figure}
\centering
\includegraphics[width=0.75\linewidth,height=\textheight,keepaspectratio,alt={False-alarm rate of the two build-differential checks on unmodified real-fix modules as the reference toolchain moves away from the module's, with Wilson 95\% intervals.}]{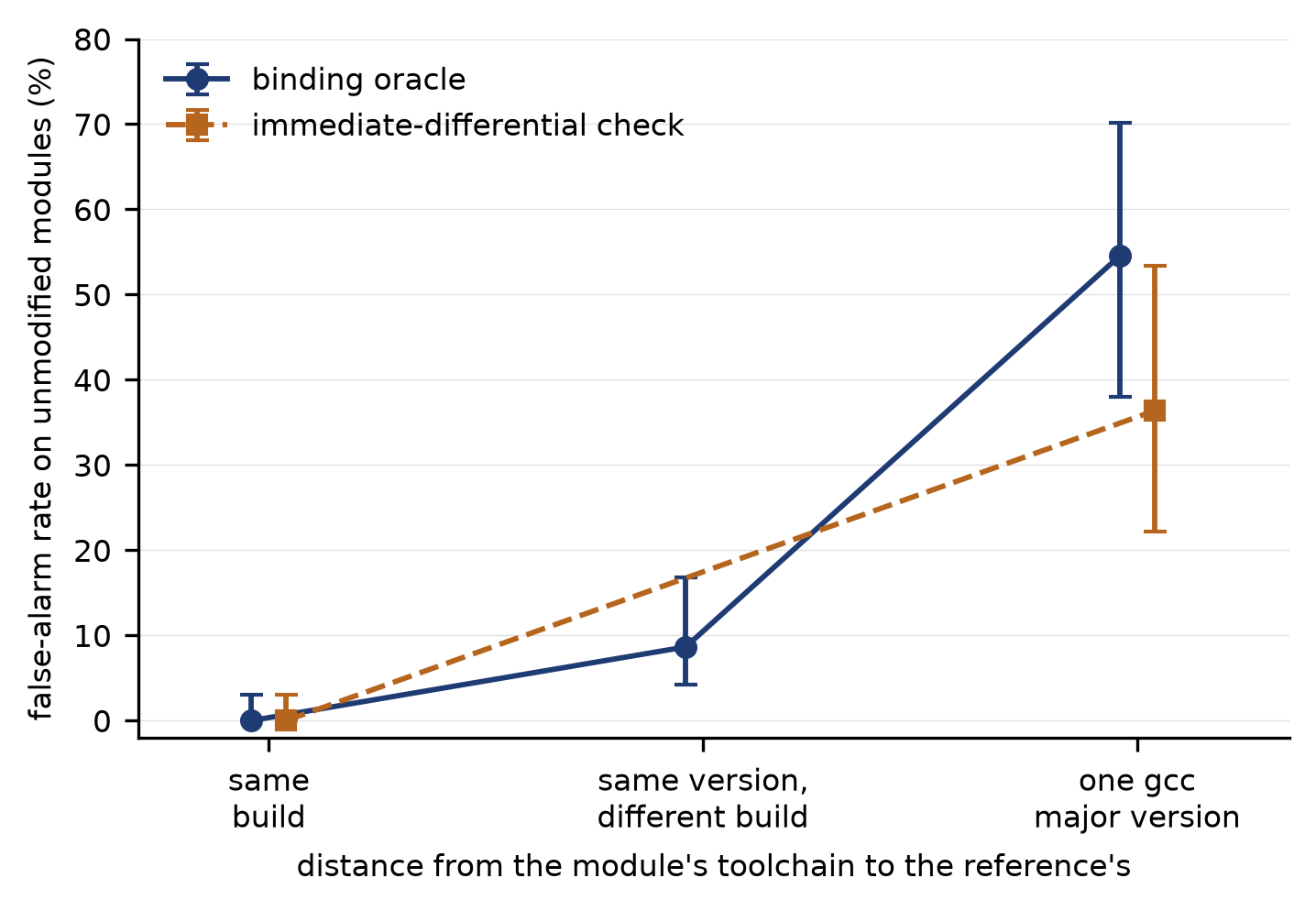}
\caption{False-alarm rate of the two build-differential checks on
unmodified real-fix modules as the reference toolchain moves away from
the module's, with Wilson 95\% intervals.}
\Description{False-alarm rate of the two build-differential checks on unmodified real-fix modules as the reference toolchain moves away from the module's, with Wilson 95\% intervals.}
\end{figure}

\emph{Blind spots.} Three kinds of fault pass the binding check by
construction. A rebinding between copies with equal bytes is invisible
to the content digest. An instruction change that touches no relocation
passes it, and the immediate check finds all 1,111 constant mutants. A
call bound to the kernel's copy of a function the module also carries
matches by name. This is the AArch64 openEuler fault, and the
stale-binding check flags all 19 injected cases of it.

\emph{Cost.} The binding check took a median of 8.1 s per module, which
adds 0.8\% to 3\% to a kpatch-build run when the generator's own patched
objects are the reference. An independent reference adds a compile of
the touched objects, and the scope check three.

\begin{quote}
\textbf{Finding 10.} False alarms depend on the generator and the
toolchain. No held-out kpatch-build fix alarmed, while 5 of 14 klp-build
modules did, and so did 18 of 33 modules checked against a compiler one
major version away. The binding check takes a median of 8.1 s per
module, 0.8\% to 3\% of a kpatch-build run.
\end{quote}

\section{Discussion}\label{discussion}

\subsection{What the kernel's signals
mean}\label{what-the-kernels-signals-mean}

A module that loads, reports \texttt{enabled} and completes its
transition has been accepted by the kernel. It has not been shown to put
its fix into effect, and every real fault of this study passed all three
signals (Section 5.3).

The clone omission repeats, inside one kernel, a failure that Nappa et
al.~found across applications. A host stays exposed when vulnerable code
exists in several copies and an update reaches only one, and the owners
of such hosts typically believe that they have patched {[}64{]}. In the
shipped faults the vulnerable body is the clone that the kernel calls,
the fixed copy in the module is never reached, and the vendors'
advisories list the CVE as fixed (Section 5.1). Live-patch status
reports should therefore separate ``accepted by the kernel'' from
``verified against the fix'', and should treat an unfinished transition
as a failure rather than read \texttt{enabled} alone.

\subsection{For generator developers}\label{for-generator-developers}

The clone omission follows from a rule, so it recurs for every fix whose
change lands only in a clone with its own ftrace entry. klp-build, Xen's
livepatch-build-tools and Ksplice show that the clone can be patched
directly (Table 7). kpatch could do the same, as the open pull request
proposes {[}6{]}, or mark the parent changed whenever any child changed,
as it already does for children without an entry.

A generator also holds, at the end of a build, everything a self-check
needs. A scope self-check compares the functions that differ between the
generator's own original and patched objects with the module's table,
and it would have flagged the openEuler module and every clone module of
Section 5.2. A binding self-check resolves each symbol position against
the kernel image as the kernel will, and it would have flagged the
\texttt{pwq\_cache} module. With the generator's own objects as the
reference, the comparison adds under 3\% to a build (Section 5.4).

klp-build's first release shows why such checks matter most when a
generator is new. Its rule for static local variables has the same form
as kpatch's clone rule. A fixed list that is right for state is wrong
for a table of code addresses, and the result is a fix that does not
run.

\subsection{For distributions}\label{for-distributions}

In the modules six distributions ship we found three security
livepatches whose fix does not fully run, from three distributions and
through the same generator rule (Section 5.1). That is evidence about
these pipelines, which can be checked because the kernel source and
fixes behind every module are public. We suggest two changes. A scope
and binding check should run after module generation and before signing,
where a failure costs a rebuild rather than an incident. Every shipped
livepatch should also record its generator version next to the kernel
and compiler, because the same fix, compiler and kernel gave a faithful
module with one kpatch-build release and an unfaithful one with the
release before it (Section 5.2).

The same check applies to fixes that a vendor rewrites for live
patching, such as the unit of Section 5.1 whose version of the fix
leaves a changed function out. A comparison with the upstream fix flags
such a left-out function for review before release.

Operators should also know what a generator leaves out by design.
klp-build disables a tracepoint or debug message in a patched function
when its key lives in another module, and reports this only as a build
warning {[}53{]}. A patched KVM function in RHEL 10 therefore emits none
of its trace events.

\section{Threats to validity}\label{threats-to-validity}

\subsection{Internal validity}\label{internal-validity}

The checks and the operators are ours, so a check could be fitted to the
faults it is scored on. The checks never see whether or where a fault
was injected (Section 3.4), their rules were set on the design corpora
only, and the held-out draw, the census and the scope studies were
scored with checkers fixed beforehand. The stale-binding check was
designed for the fault it targets, so its result shows that it finds
that fault and does not estimate a rate. The real faults of Table 8 were
not written by us, and they are the main evidence for RQ4. Because
kpatch-build's own patched objects share patch application and compiler
invocation with the module, we also report a reference compiled outside
the generator.

\subsection{Construct validity}\label{construct-validity}

Whether mutation scores track real fault detection is debated {[}1, 32,
70{]}, and the choice of operators matters {[}36{]}. Each operator
except \texttt{constant} models a class that a real kpatch defect
produced, so we claim the class rather than the exact defect and report
real faults first. The defect symptoms and classes were coded from
commit messages and diffs, so the archive gives the line of the message
or the diff that decides each code. Table 8 gives the evidence for each
real fault, for most of them a running kernel. We claim that a fix is
not in effect, not that its fault can be exploited. The SUSE triage was
done on SUSE's shipped kernels and livepatch sources, and only a sample
of it on running SUSE kernels. A change counts as outside the claimed
fix when the CVE record does not name its commit. A record that leaves
out a commit the fix needs would therefore hide an omission, so the
archive lists each such commit with its record.

\subsection{External validity}\label{external-validity}

The real fixes come from three stable branches and from Linux 6.19 and
are capped at small fixes, as most kernel fixes are {[}76{]}. Vendor
kernels diverge from stable branches {[}43{]}. Whether a fix meets the
clone rule depends on how the compiler splits functions, and the 0.53\%
share comes from fixes built with gcc 13.3, while the shipped faults
were built with older GCC releases (Table 5), so other compilers and
options may give a higher or lower share. kpatch-build is the primary
generator, and klp-build, klp-ccp and Ksplice enter through RHEL 10,
SUSE and Oracle. The checks run on x86-64 and AArch64, the immediate
check on x86-64 only, and no kernel built with link-time optimisation or
control-flow integrity is in the study. Kylin Server V10 serves its
hotpatches only to licensed systems {[}39{]} and is not in the study,
and Debian 13 packages the kpatch tools but no modules. Most judged
Ubuntu rows are judged on part of their listed fixes, so for Ubuntu the
verdicts are a lower bound on left-out functions. One faulty fix in each
of three distributions is too few to give any distribution a rate of its
own.

\subsection{Conclusion validity}\label{conclusion-validity}

Rates are given with their numerators and denominators, and inconclusive
verdicts and failed builds are counted, never dropped. Mutants of one
package are not independent, so paired comparisons are read as
discordant counts.

\section{Related work}\label{related-work}

Table 11 sets the closest lines of work against LPFid by what each
judges and by the evidence it takes as proof that a patch works. None of
them compares a delivered patch with an independent build of its source
fix.

\begin{longtable}[]{@{}
  >{\raggedright\arraybackslash}p{(\linewidth - 6\tabcolsep) * \real{0.2500}}
  >{\raggedright\arraybackslash}p{(\linewidth - 6\tabcolsep) * \real{0.2500}}
  >{\raggedright\arraybackslash}p{(\linewidth - 6\tabcolsep) * \real{0.2500}}
  >{\raggedright\arraybackslash}p{(\linewidth - 6\tabcolsep) * \real{0.2500}}@{}}
\caption{Prior work on judging delivered patches, what each judges, and
the evidence it takes as proof that the patch works.}\tabularnewline
\toprule\noalign{}
\begin{minipage}[b]{\linewidth}\raggedright
Work
\end{minipage} & \begin{minipage}[b]{\linewidth}\raggedright
What is judged
\end{minipage} & \begin{minipage}[b]{\linewidth}\raggedright
Evidence that the patch works
\end{minipage} & \begin{minipage}[b]{\linewidth}\raggedright
Compared with an independent build of the fix
\end{minipage} \\
\midrule\noalign{}
\endfirsthead
\toprule\noalign{}
\begin{minipage}[b]{\linewidth}\raggedright
Work
\end{minipage} & \begin{minipage}[b]{\linewidth}\raggedright
What is judged
\end{minipage} & \begin{minipage}[b]{\linewidth}\raggedright
Evidence that the patch works
\end{minipage} & \begin{minipage}[b]{\linewidth}\raggedright
Compared with an independent build of the fix
\end{minipage} \\
\midrule\noalign{}
\endhead
\bottomrule\noalign{}
\endlastfoot
KShot {[}102{]} & Kernel patch applied at run time & No panic, crash or
log error & No \\
FortifyPatch {[}94{]} & Integrity of a deployed live patch & Correctness
assumed & No \\
HERA {[}67{]} & Firmware hot patch built by diffing two builds & One
exploit stops working & No \\
RapidPatch {[}23{]} & Hot patch rewritten by hand from the source fix &
Safety verifier; a written patch counts as a fix & No \\
InstaGuard {[}9{]} & Rule-based hot patch & Exploit blocked, or the rule
read against the released fix & By hand \\
Patch presence tests {[}15, 96{]} & Binary & Signature of the fix's
change site & Change site only \\
VeriBin, cozy {[}24, 88{]} & Patched binary & Comparison with the
original binary & No \\
PROTEOS {[}17{]} & Whole operating system process & System works before
and after; state invariants hold & No \\
Patch correctness checking {[}16, 41, 92{]} & Program repair patch &
Tests, crashes, or a reading against the developer's fix & Through
generated tests \\
Patch deployment studies {[}64{]} & Host & Fixed version installed &
No \\
LPFid & Livepatch module & Scope, binding and body against a reference
compile and the kernel image & Yes \\
\end{longtable}

\subsection{Live patching and the evidence it
uses}\label{live-patching-and-the-evidence-it-uses}

Live update has been built at many grains, from functions in C programs
{[}65{]} and the Linux kernel {[}2{]} to whole schedulers {[}57, 63{]},
operating system processes {[}17{]} and whole kernels {[}33{]}.
Commercial services such as KernelCare and AIX Live Update ship binary
packages only {[}26, 84{]}, so no reference can be built from a
published source and they are outside our study. The K42 authors
proposed preparing updates by comparing changed object files and warned
that source changes ``can have far-reaching and unpredictable
consequences'' {[}4{]}. kpatch-build and klp-build work this way, under
a consistency model that combines kGraft's per-task switching with
kpatch's stack checks {[}11, 47{]}. PROTEOS showed that an update is
unsafe when one invocation runs the old version of one function and the
new version of another {[}17{]}, the mix that a livepatch without its
clone produces for as long as it is loaded. This work defines how new
code reaches a running system and when each task uses it. It judges an
update by whether the system keeps working, by a specification of the
updated program {[}21{]}, by systematic tests at the possible update
points {[}22{]} or by system call deviations between patched and
unpatched runs {[}61{]}, and none of it compares a finished module with
an independent compile of the patched source. Diverse double-compiling
{[}85{]}, translation validation {[}66{]}, regression verification
{[}18, 19{]} and levels of binary equivalence {[}13{]} compare two
builds or programs for equivalence. DiffKemp does so for Linux kernel
versions at scale, in LLVM IR, allowing differences that keep the
semantics, such as a changed structure layout or source line number
{[}58{]}. LPFid asks the narrower question whether the module and an
independent compile name the same targets.

Evaluations of kernel and firmware patching judge a patch by a quiet
log, a blocked exploit, new code in use or a hand comparison with an
official or hand-written patch {[}9, 10, 23, 67, 78, 81, 91, 101,
102{]}, FortifyPatch assumes that deployed patches are correct {[}94{]},
and studies of patch deployment stop at installation {[}14, 64{]}. Hanna
et al.~review 140 hot-fixing papers and list measuring a hot fix's
effectiveness after deployment among the open challenges {[}20{]}, and a
recent systematisation finds patch validation the least measured task of
vulnerability research and asks for validators with known error rates
{[}40{]}. The fixes for silent symbol binding and the regression tests
for its diff steps that klp-build gained in August 2026 {[}55, 74, 75{]}
do not score a finished module against an independent compile.

\subsection{Patch presence testing}\label{patch-presence-testing}

Patch presence tests turn the change site of a source patch into a
binary signature and treat immediates and addresses as classes, because
their values are not stable across builds {[}12, 15, 31, 90, 93,
96--99{]}. Inlining already weakens these tests on ordinary binaries
{[}28{]}. A livepatch module contains the change site by construction,
so a presence test can report it patched while a call binds to the wrong
copy or never runs (Section 5.3). LPFid keeps target identity and
offset, at the price of sensitivity to the toolchain (Fig. 7). VeriBin
{[}88{]} and cozy {[}24{]} compare an original binary with its patched
binary, not a module with an independent compile of its fix.

\subsection{Fix correctness and patch correctness
checking}\label{fix-correctness-and-patch-correctness-checking}

Other work asks whether the source fix is right, through studies of
incomplete and bug-inducing fixes {[}42, 95{]}, directed fuzzing from
the bug's reproducer {[}56, 89{]} and review rules {[}44{]}, while LPFid
takes the source fix as given (Section 3.1). Kernel repair benchmarks
show how weak a crash-based oracle is. RGym found 14 of 31 crash-free
patches wrong {[}80{]}, KAGENT 41 of 79 {[}59{]}, and KGym notes that a
patch can stop a crash and still change functionality {[}60{]}. In
program repair, test suites generated against the developer's fix
labelled fewer than a fifth of incorrect patches {[}41{]}, and an oracle
that rejects patches causing crashes or memory errors caught at most
18.8\% of overfitting patches {[}92{]}. Yang et al.~leave out checks
against the developer's patch, because no such patch exists when a bug
is first repaired {[}92{]}, and a survey of 42 studies finds such checks
used mainly to evaluate repair tools, because that patch is rarely
available in practice {[}16{]}. A livepatch is built from a published
fix, so LPFid can use that fix as its oracle. Le et al.~ask for such
reliability studies of evaluation methods outside program repair
{[}41{]}, and RQ3 is one for live patching.

\subsection{Test oracles and mutation
analysis}\label{test-oracles-and-mutation-analysis}

The binding check is a derived pseudo-oracle {[}3{]} and a differential
test {[}62{]}. Differential oracles are only as useful as their
false-alarm rate, and Herbold and Tunkel found deviations between
machine learning libraries too frequent to separate faults from them
{[}25{]}. Following Jahangirova et al., we judge each check on missed
faults and false alarms and keep the mutants that evaluate a check apart
from those used to design it {[}27{]}. Mutation analysis is the standard
way to measure what a check detects {[}30, 69{]}, a mutant that a
compiler optimises back to the parent is discarded {[}35{]}, and whether
mutants stand in for real faults remains debated {[}1, 32, 70{]}.

\section{Conclusion}\label{conclusion}

A Linux livepatch can load, report itself enabled and finish its
transition while the fix it was built from is not in effect. This paper
presented an empirical study of this failure, across the livepatches of
six distributions, Oracle's Ksplice updates, and modules built from real
kernel fixes with both open generators.

Shipped livepatches almost always put their fix into effect, but three
security livepatches, the openEuler hotpatch and two whose details are
withheld, do not run all of it, because the changed code sits in a
function clone that the module carries but never registers. One of them
shipped for 19 months before it was corrected. The cause is one kpatch
rule, which about one in 190 of the small stable fixes we sampled
triggers, while klp-build, Xen's tools and Ksplice patch the clone. One
further vendor unit, also withheld, leaves a changed function out,
because the vendor's own version of that fix does not change it. The
open generators also built other wrong modules from real fixes without a
warning. The kernel's signals noticed none of these faults, and a
comparison with an independent compile flagged all of them in seconds
per module. Generators and distributions can run this comparison after
the build and before signing, and live-patch status reports should
separate ``accepted by the kernel'' from ``verified against the fix''.

\section*{Responsible disclosure}\label{responsible-disclosure}
\addcontentsline{toc}{section}{Responsible disclosure}

We reported each faulty livepatch of Section 5.1 to its vendor before
any detail was public. We reported the openEuler hotpatch to the
openEuler security team on 31 October 2026. The team reproduced the
omission on 7 November, released the corrected hotpatch ACC-1-7 on 25
November and its advisory openEuler-HotPatchSA-2026-1000 on 27 November,
and agreed that the paper names the hotpatch. We reported the three
further cases of Section 5.1 to their vendors' security teams in
November 2026, and their details are withheld from this version until
those disclosures close. On 28 November we added our evidence, without
the withheld cases, to the public kpatch report of the same omission and
its proposed fix {[}5, 6{]}, and reported the klp-build jump-table fault
to the kernel's live-patching list {[}34{]}. We triggered no
vulnerability, ran every test on our own machines and virtual machines,
and publish no exploit.

\section*{Data availability}\label{data-availability}
\addcontentsline{toc}{section}{Data availability}

The data, injected faults, checks and result files that support the
findings of this study are archived on Zenodo at
\url{https://doi.org/10.5281/zenodo.24644743} (version 1.3.1; concept
DOI \url{https://doi.org/10.5281/zenodo.23408955}) and mirrored at
\url{https://github.com/kazuru-chidumbwe/lpfid}. The archive index names
the file behind each result. The RHEL 10 modules are given as verdicts
and hashes, since Red Hat's packages may not be redistributed. The files
of Section 5.1 for the openEuler hotpatch, whose disclosure is complete,
are in the archive. The evidence behind the three cases under
coordinated disclosure is frozen in one archive, whose SHA-256 is given
in the repository's WITHHELD-EVIDENCE.md, and the archive will be added
unchanged once those disclosures allow.

The checkers and operators that produce the verdicts are in the same
archive. DOI \url{https://doi.org/10.5281/zenodo.24644743}.

\section*{References}\label{references}
\addcontentsline{toc}{section}{References}

\protect\phantomsection\label{refs}

\appendix

\section{The binding check and the position
check}\label{the-binding-check-and-the-position-check}

Algorithm 1 gives the binding check of Section 3.4.2, and Algorithm 2
the position check of Section 3.4.4.

\begin{verbatim}
Algorithm 1: Binding check
Input:  module M; reference objects R1..Rk;
        optional pin vmlinux V and pin build tree D (for the position check)
Output: overall verdict; multiset and sequence verdicts; findings

 1  FM <- { name -> (section, start, size) : defined STT_FUNC symbols of M with size > 0 }
 2  FR <- the same over R1..Rk; if several references define a name, the first one wins
 3  C  <- { f : f in FM and f in FR }            // functions with a reference
 4  for each f in C (sorted by name) do
 5      LM <- Relocs(M, FM[f]);  LR <- Relocs(R(f), FR[f])
 6      SM <- [ (type(r), Target(r)) : r in LM, ordered by offset ]
 7      SR <- [ (type(r), Target(r)) : r in LR, ordered by offset ]
 8      eqMulti[f] <- (Multiset(SM) = Multiset(SR))
 9      eqSeq[f]   <- (SM = SR)
10  BM <- compiler banners of M;  BR <- union of compiler banners of R1..Rk
11  toolchainOK <- (BM is empty) or (BR is empty) or (BM intersect BR is not empty)
12  for mode in {multi, seq} do
13      if not toolchainOK then v[mode] <- INCONCLUSIVE_TOOLCHAIN
14      else if C is empty then v[mode] <- NO_COMMON_FUNCTIONS
15      else if eq[mode][f] for all f in C then v[mode] <- CONSISTENT
16      else v[mode] <- DIVERGENT
17  vPos <- PositionCheck(M, { f -> source file of f's reference }, V, D)   // Algorithm 2
18  if vPos in {NOT_CHECKED, NOT_APPLICABLE} then vPos <- CONSISTENT
19  overall <- the worse of v[seq] and vPos in the order DIVERGENT < LOAD_FAIL
        < INCONCLUSIVE_TOOLCHAIN < NO_COMMON_FUNCTIONS < INCONCLUSIVE < CONSISTENT
20  report overall, v[multi], v[seq], vPos, per-function differences,
        and the functions of M that have no reference (listed, not judged)

Target(r) for relocation r with symbol s, type t and addend a:
21  e <- a + 4 if t is PC-relative (PC32, PLT32, GOTPCRELX, REX_GOTPCRELX) else a
22  if s is a section symbol then
23      if the section holds strings and 0 <= e < its size then
24          return "str:" + the C string at e, with a pr_fmt prefix replaced (N3)
25      if N2 and a FUNC or OBJECT symbol g in that section covers e then
26          return WithOffset(NormName(name(g)), e - start(g))
27      return WithOffset("sec:" + family of the section name, e)
28  return WithOffset(NormName(name(s)), e)

NormName(n):  strip ".klp.sym.<obj>." and ",<pos>" (N0); replace a trailing ".<digits>" by ".N" (N1)
WithOffset(n, d): n if d = 0, else n followed by the signed offset d (A1)
\end{verbatim}

Numbered data objects follow rule N1 (Table 12). When both sides
identify the object, the label is a digest of its size, its bytes and
the relocations inside it. A livepatch symbol that names the kernel's
own copy keeps the plain name and is left to the position check.

\begin{verbatim}
Algorithm 2: Position check
Input:  module M; map file(f) from function f to the source file of its reference object
        (basename of the first STT_FILE symbol); pin vmlinux V; pin build tree D
Output: per-symbol statuses; module verdict

 1  for each distinct pair (function f, symbol ".klp.sym.<obj>.<name>,<pos>")
        used by a .klp.rela relocation in M do
 2      if obj = vmlinux then I <- Index(V, order = address)
 3      else if <obj>.ko is found under D then I <- Index(<obj>.ko, order = symbol table)
 4      else status <- INCONCLUSIVE; continue
 5      copies <- I[name]                         // list of (address, source file)
 6      if copies is empty                         then status <- LOAD_FAIL      // no such symbol
 7      else if pos = 0 and |copies| = 1           then status <- CONSISTENT
 8      else if pos = 0                            then status <- LOAD_FAIL      // ambiguous name
 9      else if pos > |copies|                     then status <- LOAD_FAIL      // no such copy
10      else if |copies| = 1                       then status <- CONSISTENT
11      else if file(f) unknown, or not exactly one copy is in file(f) then status <- INCONCLUSIVE
12      else if file of copies[pos] = file(f)      then status <- CONSISTENT
13      else                                            status <- DIVERGENT     // wrong copy
14  verdict <- NOT_APPLICABLE if no such symbol; else the worst status in the order
        DIVERGENT < LOAD_FAIL < INCONCLUSIVE < CONSISTENT

Index(object, order): for every defined FUNC, OBJECT or NOTYPE symbol, record (address, file),
    where file is the most recent preceding STT_FILE symbol for local symbols and none for globals;
    group by name; order each group by address (vmlinux) or by symbol-table position (modules).
\end{verbatim}

\begin{longtable}[]{@{}
  >{\raggedright\arraybackslash}p{(\linewidth - 4\tabcolsep) * \real{0.3333}}
  >{\raggedright\arraybackslash}p{(\linewidth - 4\tabcolsep) * \real{0.3333}}
  >{\raggedright\arraybackslash}p{(\linewidth - 4\tabcolsep) * \real{0.3333}}@{}}
\caption{Naming rules of the binding check. Relocations inside the
compared functions are compared. Sites outside the function symbol,
generator init and cleanup, a lone fentry call against a nop, and the
side tables of Section 3.4.4 are not compared. There is no list of
target names to ignore.}\tabularnewline
\toprule\noalign{}
\begin{minipage}[b]{\linewidth}\raggedright
Rule
\end{minipage} & \begin{minipage}[b]{\linewidth}\raggedright
What it does
\end{minipage} & \begin{minipage}[b]{\linewidth}\raggedright
Why
\end{minipage} \\
\midrule\noalign{}
\endfirsthead
\toprule\noalign{}
\begin{minipage}[b]{\linewidth}\raggedright
Rule
\end{minipage} & \begin{minipage}[b]{\linewidth}\raggedright
What it does
\end{minipage} & \begin{minipage}[b]{\linewidth}\raggedright
Why
\end{minipage} \\
\midrule\noalign{}
\endhead
\bottomrule\noalign{}
\endlastfoot
N0 &
\texttt{.klp.sym.\textless{}obj\textgreater{}.\textless{}name\textgreater{},\textless{}pos\textgreater{}}
becomes \texttt{\textless{}name\textgreater{}} & The position is checked
separately (Algorithm 2) \\
N1 & A compiler-numbered suffix
\texttt{.\textless{}digits\textgreater{}} becomes \texttt{.N}; a
numbered data object the relocation identifies is also labelled by its
content & The number differs between builds; which copy is bound does
not \\
N2 & Section symbol plus offset becomes the symbol covering that offset
& kpatch turns section-relative references into named symbols \\
N3 & A module-name \texttt{pr\_fmt} prefix in a referenced string
becomes \texttt{\textless{}pfx\textgreater{}:} & The prefix differs
between module and reference \\
(always) & A target in a string section becomes the string itself; other
sections become their family (\texttt{.rodata}, \texttt{.data}, \ldots)
& String merging and per-symbol section names differ between builds \\
A1 & The effective offset into the target is part of the target
(\texttt{sym+0x8}) & \texttt{sym+8} is a different binding from
\texttt{sym+0} \\
N4 & For program-counter-relative types, the offset bias is the distance
from the field to the end of its decoded instruction & The bias is 4
only when the field ends the instruction \\
N5 & A named label in a string section becomes the string it points at &
kpatch keeps literals behind \texttt{.LCn} labels \\
Toolchain & Compiler banners in \texttt{.comment} must overlap, else
INCONCLUSIVE & Two builds of one compiler version can inline
differently \\
\end{longtable}

On the kernel image of one pin, the position check resolves all 36,440
bindings over 1,583 duplicated names to the right copy.

\section{Bindings of the shipped
modules}\label{bindings-of-the-shipped-modules}

Among the shipped functions that the binding check can judge, only the
AArch64 openEuler builds bind a reference to a different entity from the
reference compile (Table 13). Where a patched function differs, the same
target is written two ways, such as an array plus 368 against the
array's section plus 368, or two identical functions that the compiler
folded into one. An address check finds the same byte in each case. On
x86-64 every constant operand of every patched function matches the
reference. Of the 33 Ubuntu modules that differ, 14 name a record two
ways, and in 19 the module's code differs because the reference lacks a
fix that Canonical applied but the changelog does not name, so the
binding check cannot judge these functions.

\begin{longtable}[]{@{}
  >{\raggedright\arraybackslash}p{(\linewidth - 6\tabcolsep) * \real{0.2500}}
  >{\raggedright\arraybackslash}p{(\linewidth - 6\tabcolsep) * \real{0.2500}}
  >{\raggedright\arraybackslash}p{(\linewidth - 6\tabcolsep) * \real{0.2500}}
  >{\raggedright\arraybackslash}p{(\linewidth - 6\tabcolsep) * \real{0.2500}}@{}}
\caption{The binding check on unmodified shipped modules. Packages that
did not score stay in the denominator. RHEL 9 modules carry no compiler
banner, so they were compared with the toolchain gate
off.}\tabularnewline
\toprule\noalign{}
\begin{minipage}[b]{\linewidth}\raggedright
Corpus
\end{minipage} & \begin{minipage}[b]{\linewidth}\raggedright
Modules
\end{minipage} & \begin{minipage}[b]{\linewidth}\raggedright
Patched functions that match
\end{minipage} & \begin{minipage}[b]{\linewidth}\raggedright
Modules that differ, and why
\end{minipage} \\
\midrule\noalign{}
\endfirsthead
\toprule\noalign{}
\begin{minipage}[b]{\linewidth}\raggedright
Corpus
\end{minipage} & \begin{minipage}[b]{\linewidth}\raggedright
Modules
\end{minipage} & \begin{minipage}[b]{\linewidth}\raggedright
Patched functions that match
\end{minipage} & \begin{minipage}[b]{\linewidth}\raggedright
Modules that differ, and why
\end{minipage} \\
\midrule\noalign{}
\endhead
\bottomrule\noalign{}
\endlastfoot
Amazon Linux 2023, x86-64 & 506 & all but 6 & 6: CVE-2023-5090, one
address named two ways \\
Amazon Linux 2023, AArch64 & 462 & all & none \\
RHEL 9 & 71 & 1,172 of 1,178 & 3: one function named two ways; 9 not
scored \\
RHEL 10 (klp-build) & 14 & 566 of 572 & 5: strings named two ways, or a
line number klp-build keeps \\
openEuler, both architectures & 14 & 220 of 222 & 2: a stub offset and a
descriptor named two ways \\
OpenAnolis 7.7 & 38 & all & none \\
Ubuntu 22.04 & 38 & 1,069 of 1,194 & 33: 14 a record named two ways; 19
code that differs from the reference \\
\end{longtable}

\section{Collection, references and triage
examples}\label{collection-references-and-triage-examples}

\emph{Collection and reference builds.} Canonical delivers its modules
only to attached machines, so we collected them through an Ubuntu Pro
subscription, letting the Livepatch client apply its module on each
Ubuntu 22.04 kernel in a guest. The reference is the Ubuntu kernel
source at the module's version, patched with the fixes of the CVEs the
client lists, built with Ubuntu's full make command and the compiler the
module records. Canonical's modules carry kpatch-build's sections, such
as \texttt{.kpatch.funcs} and \texttt{.kpatch.strings}, so we treat them
as kpatch-build output. Ubuntu's build passes
\texttt{CONFIG\_DEBUG\_SECTION\_MISMATCH=y}, which keeps static
functions with one caller out of line, and every patched object of
Canonical's modules records the resulting flag. The fixes come from the
kernel changelog, and a module whose listed CVE has no identified fix is
judged on the fixes that are identified. A changed function in a driver
that the shipped kernel does not build is not counted. A control module
had to pass before any Ubuntu result counted, and the Ubuntu 24.04
series failed its control and is not scored.

Oracle builds its live patches with Ksplice, whose updates are sets of
kernel objects with a patch record for each replaced function rather
than livepatch modules {[}2, 68{]}. From an Oracle Cloud instance we
downloaded the newest update package for every Oracle Linux 9 kernel
build, and our reader reads all but 56 of their 181,860 updates. On two
running kernels with every update applied by Oracle's client, Ksplice
redirects exactly the functions the reader lists, 93 of 93 and 452 of
452. A scored Oracle unit is a Ksplice update on an Oracle build of a
RHEL 9 corpus kernel, for a CVE that RHEL's livepatch for that kernel
also fixes. RHEL's own fix file is the reference, so the two vendors'
patches for one fix on one kernel differ only in the tool that made
them. This gives 192 units on 41 Oracle builds of 23 RHEL kernels.

Oracle also serves Ksplice updates for Ubuntu kernels through Ksplice
Desktop. Frame A holds every such update, on the Ubuntu 22.04 kernels
whose livepatches we scored, for a CVE that Canonical's livepatch also
lists, 288 units on 31 kernels, and frame B a random sample of 200 other
units. The references are built as for Ubuntu's livepatches.

SUSE delivers its livepatches only to registered systems, so we
collected every livepatch package for every kernel of SUSE Linux
Enterprise Server 15 SP6 and SP7 through an evaluation subscription,
with the matching kernel and source packages. This gives 766 units on 60
kernels, 708 of which carry a fix. SUSE's build passes no
code-generation setting on the make line, and the reference matches
SUSE's shipped kernels. Of the 208,542 reference functions found by name
in the shipped kernel of the same release, 97.7\% have the same size and
none is missing, on the 43 of the 56 releases with a reference build
whose kernel packages the subscription's repositories carry.

\emph{Triage examples.} SUSE's own kernels agree with the static triage.
With SUSE's livepatch loaded, each removal from an epoll set passes
through the left-out \texttt{do\_epoll\_ctl} into SUSE's replacement of
\texttt{\_\_ep\_remove}, an AF\_ALG request enters SUSE's replacement of
\texttt{aead\_recvmsg}, and replaced callees such as
\texttt{hid\_alloc\_report\_buf} and \texttt{mptcp\_schedule\_work} are
redirected while their left-out callers are not.

In the largest group, the left-out functions change only through commits
that the CVE record does not name. SUSE's kernels tag whole series with
one CVE, such as the 15 eventpoll commits behind CVE-2026-46242, of
which the record names one, and that one changes only the function
SUSE's livepatch replaces. Behind this reason are 19 commits and two
RHEL livepatch adaptations. Nine are refactors or earlier changes of the
eventpoll removal path, six are prerequisites or companion commits, two
annotate or fix data races, and two are later fixes, one with its own
CVE. Many other units are closed by reachability. For CVE-2024-50302,
the reference marks the left-out \texttt{\_\_hid\_request} changed only
because it inlines the fixed \texttt{hid\_alloc\_report\_buf}, which
SUSE's livepatch replaces, and every affected shipped kernel calls
\texttt{hid\_alloc\_report\_buf} out of line. The vendors' own forms
keep the fix while changing other functions. SUSE's livepatch for
CVE-2026-31431 runs the AEAD request out of place in its own copy of
\texttt{\_aead\_recvmsg}. Two Ubuntu fixes add a field to a structure so
that an object can be freed after a read-copy-update (RCU) grace period.
A live update cannot change the layout of objects already in memory, so
Oracle's updates wait for the grace period or allocate a separate record
instead. In the 121 SUSE units for CVE-2025-38206,
\texttt{exfat\_create\_upcase\_table} keeps its inlined copy of the old
\texttt{exfat\_free\_upcase\_table}, but the double free that the fix
closes needs a teardown path that these kernels, based on Linux 6.4, do
not have. SUSE's livepatch for CVE-2026-23240 leaves
\texttt{tls\_sw\_write\_space} unchanged. Its replaced cancel path sets
\texttt{BIT\_TX\_SCHEDULED} before it cancels the work, so the old
function can no longer schedule it, and the remaining window is the one
SUSE's kernel fix also leaves, since Linux 6.4 lacks
\texttt{disable\_delayed\_work\_sync()}.

\end{document}